\documentclass[longauth]{aa}

\usepackage{graphicx}
\usepackage{natbib}
\usepackage{scalerel}

\usepackage[table]{xcolor}

\usepackage{txfonts}
\usepackage[pdfencoding=auto,psdextra]{hyperref}
\hypersetup{
    colorlinks=true,
    linkcolor=blue,
    filecolor=magenta,      
    urlcolor=blue,
    citecolor=blue
}
\makeatletter
\renewcommand*\aa@pageof{, page \thepage{} of \pageref*{LastPage}}
\makeatother

\usepackage[utf8]{inputenc}

\usepackage[switch, modulo]{lineno}
              
\renewcommand{\linenumbers}[0]{}

\usepackage{euclid}

\begin{document}
%
%

\title{\Euclid\/: Counteracting dynamical-friction-driven inspiral of globular clusters in local Universe dwarf galaxies\thanks{This paper is published on behalf of the Euclid Consortium.}}


\newcommand{\orcid}[1]{} 
\author{P.~Boldrini\thanks{\email{boldrini@iap.fr}}\inst{\ref{aff1}}
\and T.~Saifollahi\orcid{0000-0002-9554-7660}\inst{\ref{aff2},\ref{aff3}}
\and A.~Claeyssens\orcid{0000-0001-7940-1816}\inst{\ref{aff4}}
\and A.~Lan\c{c}on\orcid{0000-0002-7214-8296}\inst{\ref{aff2}}
\and G.~van~de~Ven\orcid{0000-0003-4546-7731}\inst{\ref{aff5}}
\and S.~S.~Larsen\orcid{0000-0003-0069-1203}\inst{\ref{aff6}}
\and M.~Hilker\orcid{0000-0002-2363-5522}\inst{\ref{aff7}}
\and K.~Voggel\orcid{0000-0001-6215-0950}\inst{\ref{aff2}}
\and N.~Hoyer\orcid{0000-0001-8040-4088}\inst{\ref{aff8}}
\and M.~Urbano\orcid{0000-0001-5640-0650}\inst{\ref{aff9},\ref{aff2}}
\and M.~Poulain\orcid{0000-0002-7664-4510}\inst{\ref{aff10}}
\and S.~de~Nicola\orcid{0000-0001-6173-5404}\inst{\ref{aff11},\ref{aff12}}
\and S.~Martocchia\orcid{0000-0001-7110-6775}\inst{\ref{aff13}}
\and M.~Baes\orcid{0000-0002-3930-2757}\inst{\ref{aff14}}
\and J.~Rom\'an\orcid{0000-0002-3849-3467}\inst{\ref{aff15}}
\and E.~Saremi\orcid{0000-0002-5075-1764}\inst{\ref{aff16}}
\and F.~Annibali\inst{\ref{aff17}}
\and Michele~Cantiello\orcid{0000-0003-2072-384X}\inst{\ref{aff18}}
\and A.~Ferr\'e-Mateu\orcid{0000-0002-6411-220X}\inst{\ref{aff19},\ref{aff20}}
\and D.~Massari\orcid{0000-0001-8892-4301}\inst{\ref{aff17}}
\and J.~D.~Sakowska\orcid{0000-0002-1594-1466}\inst{\ref{aff21}}
\and D.~Mart\'inez-Delgado\inst{\ref{aff22},\ref{aff23}}
\and J.~Junais\orcid{0000-0002-7016-4532}\inst{\ref{aff24}}
\and F.~R.~Marleau\orcid{0000-0002-1442-2947}\inst{\ref{aff25}}
\and B.~Altieri\orcid{0000-0003-3936-0284}\inst{\ref{aff26}}
\and S.~Andreon\orcid{0000-0002-2041-8784}\inst{\ref{aff27}}
\and N.~Auricchio\orcid{0000-0003-4444-8651}\inst{\ref{aff17}}
\and C.~Baccigalupi\orcid{0000-0002-8211-1630}\inst{\ref{aff28},\ref{aff29},\ref{aff30},\ref{aff31}}
\and M.~Baldi\orcid{0000-0003-4145-1943}\inst{\ref{aff32},\ref{aff17},\ref{aff33}}
\and S.~Bardelli\orcid{0000-0002-8900-0298}\inst{\ref{aff17}}
\and P.~Battaglia\orcid{0000-0002-7337-5909}\inst{\ref{aff17}}
\and A.~Biviano\orcid{0000-0002-0857-0732}\inst{\ref{aff29},\ref{aff28}}
\and E.~Branchini\orcid{0000-0002-0808-6908}\inst{\ref{aff34},\ref{aff35},\ref{aff27}}
\and M.~Brescia\orcid{0000-0001-9506-5680}\inst{\ref{aff36},\ref{aff37}}
\and S.~Camera\orcid{0000-0003-3399-3574}\inst{\ref{aff38},\ref{aff39},\ref{aff40}}
\and G.~Ca\~nas-Herrera\orcid{0000-0003-2796-2149}\inst{\ref{aff41}}
\and V.~Capobianco\orcid{0000-0002-3309-7692}\inst{\ref{aff40}}
\and C.~Carbone\orcid{0000-0003-0125-3563}\inst{\ref{aff42}}
\and M.~Castellano\orcid{0000-0001-9875-8263}\inst{\ref{aff43}}
\and G.~Castignani\orcid{0000-0001-6831-0687}\inst{\ref{aff17}}
\and S.~Cavuoti\orcid{0000-0002-3787-4196}\inst{\ref{aff37},\ref{aff44}}
\and K.~C.~Chambers\orcid{0000-0001-6965-7789}\inst{\ref{aff45}}
\and A.~Cimatti\inst{\ref{aff46}}
\and C.~Colodro-Conde\inst{\ref{aff19}}
\and G.~Congedo\orcid{0000-0003-2508-0046}\inst{\ref{aff47}}
\and L.~Conversi\orcid{0000-0002-6710-8476}\inst{\ref{aff48},\ref{aff26}}
\and Y.~Copin\orcid{0000-0002-5317-7518}\inst{\ref{aff49}}
\and H.~M.~Courtois\orcid{0000-0003-0509-1776}\inst{\ref{aff50}}
\and M.~Cropper\orcid{0000-0003-4571-9468}\inst{\ref{aff51}}
\and A.~Da~Silva\orcid{0000-0002-6385-1609}\inst{\ref{aff52},\ref{aff53}}
\and H.~Degaudenzi\orcid{0000-0002-5887-6799}\inst{\ref{aff54}}
\and G.~De~Lucia\orcid{0000-0002-6220-9104}\inst{\ref{aff29}}
\and H.~Dole\orcid{0000-0002-9767-3839}\inst{\ref{aff55},\ref{aff56}}
\and F.~Dubath\orcid{0000-0002-6533-2810}\inst{\ref{aff54}}
\and C.~A.~J.~Duncan\orcid{0009-0003-3573-0791}\inst{\ref{aff47}}
\and X.~Dupac\inst{\ref{aff26}}
\and M.~Farina\orcid{0000-0002-3089-7846}\inst{\ref{aff57}}
\and F.~Faustini\orcid{0000-0001-6274-5145}\inst{\ref{aff43}}
\and S.~Ferriol\inst{\ref{aff49}}
\and M.~Frailis\orcid{0000-0002-7400-2135}\inst{\ref{aff29}}
\and E.~Franceschi\orcid{0000-0002-0585-6591}\inst{\ref{aff17}}
\and M.~Fumana\orcid{0000-0001-6787-5950}\inst{\ref{aff42}}
\and L.~Gabarra\orcid{0000-0002-8486-8856}\inst{\ref{aff58}}
\and S.~Galeotta\orcid{0000-0002-3748-5115}\inst{\ref{aff29}}
\and K.~George\orcid{0000-0002-1734-8455}\inst{\ref{aff11}}
\and C.~Giocoli\orcid{0000-0002-9590-7961}\inst{\ref{aff17},\ref{aff33}}
\and J.~Gracia-Carpio\orcid{0000-0003-4689-3134}\inst{\ref{aff12}}
\and A.~Grazian\orcid{0000-0002-5688-0663}\inst{\ref{aff59}}
\and F.~Grupp\inst{\ref{aff12},\ref{aff60}}
\and W.~G.~Hartley\orcid{0000-0002-4563-5101}\inst{\ref{aff54}}
\and S.~V.~H.~Haugan\orcid{0000-0001-9648-7260}\inst{\ref{aff61}}
\and S.~Hemmati\orcid{0000-0003-2226-5395}\inst{\ref{aff62}}
\and W.~Holmes\orcid{0009-0007-8554-4646}\inst{\ref{aff63}}
\and I.~M.~Hook\orcid{0000-0002-2960-978X}\inst{\ref{aff64}}
\and F.~Hormuth\inst{\ref{aff65}}
\and A.~Hornstrup\orcid{0000-0002-3363-0936}\inst{\ref{aff66},\ref{aff67}}
\and K.~Jahnke\orcid{0000-0003-3804-2137}\inst{\ref{aff68}}
\and M.~Jhabvala\inst{\ref{aff69}}
\and S.~Kermiche\orcid{0000-0002-0302-5735}\inst{\ref{aff70}}
\and A.~Kiessling\orcid{0000-0002-2590-1273}\inst{\ref{aff63}}
\and B.~Kubik\orcid{0009-0006-5823-4880}\inst{\ref{aff49}}
\and M.~K\"ummel\orcid{0000-0003-2791-2117}\inst{\ref{aff60}}
\and M.~Kunz\orcid{0000-0002-3052-7394}\inst{\ref{aff71}}
\and H.~Kurki-Suonio\orcid{0000-0002-4618-3063}\inst{\ref{aff72},\ref{aff73}}
\and A.~M.~C.~Le~Brun\orcid{0000-0002-0936-4594}\inst{\ref{aff74}}
\and S.~Ligori\orcid{0000-0003-4172-4606}\inst{\ref{aff40}}
\and P.~B.~Lilje\orcid{0000-0003-4324-7794}\inst{\ref{aff61}}
\and V.~Lindholm\orcid{0000-0003-2317-5471}\inst{\ref{aff72},\ref{aff73}}
\and I.~Lloro\orcid{0000-0001-5966-1434}\inst{\ref{aff75}}
\and M.~Magliocchetti\orcid{0000-0001-9158-4838}\inst{\ref{aff57}}
\and G.~Mainetti\orcid{0000-0003-2384-2377}\inst{\ref{aff76}}
\and O.~Mansutti\orcid{0000-0001-5758-4658}\inst{\ref{aff29}}
\and S.~Marcin\inst{\ref{aff77}}
\and O.~Marggraf\orcid{0000-0001-7242-3852}\inst{\ref{aff78}}
\and M.~Martinelli\orcid{0000-0002-6943-7732}\inst{\ref{aff43},\ref{aff79}}
\and N.~Martinet\orcid{0000-0003-2786-7790}\inst{\ref{aff13}}
\and F.~Marulli\orcid{0000-0002-8850-0303}\inst{\ref{aff80},\ref{aff17},\ref{aff33}}
\and R.~J.~Massey\orcid{0000-0002-6085-3780}\inst{\ref{aff81}}
\and N.~Mauri\orcid{0000-0001-8196-1548}\inst{\ref{aff46},\ref{aff33}}
\and S.~Maurogordato\inst{\ref{aff82}}
\and E.~Medinaceli\orcid{0000-0002-4040-7783}\inst{\ref{aff17}}
\and S.~Mei\orcid{0000-0002-2849-559X}\inst{\ref{aff83},\ref{aff84}}
\and M.~Meneghetti\orcid{0000-0003-1225-7084}\inst{\ref{aff17},\ref{aff33}}
\and E.~Merlin\orcid{0000-0001-6870-8900}\inst{\ref{aff59}}
\and G.~Meylan\orcid{0000-0001-6503-0209}\inst{\ref{aff85}}
\and P.~Monaco\orcid{0000-0003-2083-7564}\inst{\ref{aff86},\ref{aff29},\ref{aff30},\ref{aff28}}
\and A.~Mora\orcid{0000-0002-1922-8529}\inst{\ref{aff87}}
\and M.~Moresco\orcid{0000-0002-7616-7136}\inst{\ref{aff80},\ref{aff17}}
\and C.~Moretti\orcid{0000-0003-3314-8936}\inst{\ref{aff29},\ref{aff28},\ref{aff30}}
\and L.~Moscardini\orcid{0000-0002-3473-6716}\inst{\ref{aff80},\ref{aff17},\ref{aff33}}
\and C.~Neissner\orcid{0000-0001-8524-4968}\inst{\ref{aff88},\ref{aff89}}
\and S.-M.~Niemi\orcid{0009-0005-0247-0086}\inst{\ref{aff90}}
\and C.~Padilla\orcid{0000-0001-7951-0166}\inst{\ref{aff88}}
\and S.~Paltani\orcid{0000-0002-8108-9179}\inst{\ref{aff54}}
\and F.~Pasian\orcid{0000-0002-4869-3227}\inst{\ref{aff29}}
\and W.~J.~Percival\orcid{0000-0002-0644-5727}\inst{\ref{aff91},\ref{aff92},\ref{aff93}}
\and V.~Pettorino\orcid{0000-0002-4203-9320}\inst{\ref{aff90}}
\and A.~Pezzotta\orcid{0000-0003-0726-2268}\inst{\ref{aff27}}
\and G.~Polenta\orcid{0000-0003-4067-9196}\inst{\ref{aff94}}
\and M.~Poncet\inst{\ref{aff3}}
\and L.~A.~Popa\inst{\ref{aff95}}
\and F.~Raison\orcid{0000-0002-7819-6918}\inst{\ref{aff12}}
\and A.~Renzi\orcid{0000-0001-9856-1970}\inst{\ref{aff96},\ref{aff97},\ref{aff17}}
\and J.~Rhodes\orcid{0000-0002-4485-8549}\inst{\ref{aff63}}
\and G.~Riccio\inst{\ref{aff37}}
\and I.~Risso\orcid{0000-0003-2525-7761}\inst{\ref{aff34},\ref{aff35},\ref{aff27}}
\and F.~Rizzo\orcid{0000-0002-9407-585X}\inst{\ref{aff29}}
\and E.~Romelli\orcid{0000-0003-3069-9222}\inst{\ref{aff29}}
\and M.~Roncarelli\orcid{0000-0001-9587-7822}\inst{\ref{aff17}}
\and B.~Rusholme\orcid{0000-0001-7648-4142}\inst{\ref{aff62}}
\and R.~Saglia\orcid{0000-0003-0378-7032}\inst{\ref{aff60},\ref{aff12}}
\and Z.~Sakr\orcid{0000-0002-4823-3757}\inst{\ref{aff98},\ref{aff99},\ref{aff100}}
\and D.~Sapone\orcid{0000-0001-7089-4503}\inst{\ref{aff101}}
\and B.~Sartoris\orcid{0000-0003-1337-5269}\inst{\ref{aff82}}
\and M.~Schirmer\orcid{0000-0003-2568-9994}\inst{\ref{aff68}}
\and P.~Schneider\orcid{0000-0001-8561-2679}\inst{\ref{aff78}}
\and A.~Secroun\orcid{0000-0003-0505-3710}\inst{\ref{aff70}}
\and E.~Sihvola\orcid{0000-0003-1804-7715}\inst{\ref{aff72},\ref{aff73}}
\and C.~Sirignano\orcid{0000-0002-0995-7146}\inst{\ref{aff96},\ref{aff97}}
\and G.~Sirri\orcid{0000-0003-2626-2853}\inst{\ref{aff33}}
\and L.~Stanco\orcid{0000-0002-9706-5104}\inst{\ref{aff97}}
\and P.~Tallada-Cresp\'{i}\orcid{0000-0002-1336-8328}\inst{\ref{aff102},\ref{aff89}}
\and A.~N.~Taylor\inst{\ref{aff47}}
\and I.~Tereno\orcid{0000-0002-4537-6218}\inst{\ref{aff52},\ref{aff53}}
\and S.~Toft\orcid{0000-0003-3631-7176}\inst{\ref{aff67},\ref{aff103}}
\and R.~Toledo-Moreo\orcid{0000-0002-2997-4859}\inst{\ref{aff104}}
\and F.~Torradeflot\orcid{0000-0003-1160-1517}\inst{\ref{aff89},\ref{aff102}}
\and I.~Tutusaus\orcid{0000-0002-3199-0399}\inst{\ref{aff105},\ref{aff106},\ref{aff99}}
\and J.~Valiviita\orcid{0000-0001-6225-3693}\inst{\ref{aff72},\ref{aff73}}
\and T.~Vassallo\orcid{0000-0001-6512-6358}\inst{\ref{aff29},\ref{aff11}}
\and Y.~Wang\orcid{0000-0002-4749-2984}\inst{\ref{aff62}}
\and J.~Weller\orcid{0000-0002-8282-2010}\inst{\ref{aff60},\ref{aff12}}
\and G.~Zamorani\orcid{0000-0002-2318-301X}\inst{\ref{aff17}}
\and F.~M.~Zerbi\orcid{0000-0002-9996-973X}\inst{\ref{aff27}}
\and I.~A.~Zinchenko\orcid{0000-0002-2944-2449}\inst{\ref{aff107}}
\and E.~Zucca\orcid{0000-0002-5845-8132}\inst{\ref{aff17}}
\and C.~M.~Gutierrez\orcid{0000-0001-7854-783X}\inst{\ref{aff19},\ref{aff20}}
\and K.~Tanidis\orcid{0000-0001-9843-5130}\inst{\ref{aff108}}
\and D.~Scott\orcid{0000-0002-6878-9840}\inst{\ref{aff109}}}
										   
\institute{Observatoire de Paris, PSL Research University 61, avenue de l'Observatoire, 75014 Paris, France\label{aff1}
\and
Universit\'e de Strasbourg, CNRS, Observatoire astronomique de Strasbourg, UMR 7550, 67000 Strasbourg, France\label{aff2}
\and
Centre National d'Etudes Spatiales -- Centre spatial de Toulouse, 18 avenue Edouard Belin, 31401 Toulouse Cedex 9, France\label{aff3}
\and
Centre de Recherche Astrophysique de Lyon, UMR5574, CNRS, Universit\'e Claude Bernard Lyon 1, ENS de Lyon, 69230, Saint-Genis-Laval, France\label{aff4}
\and
Department of Astrophysics, University of Vienna, T\"urkenschanzstrasse 17, 1180 Vienna, Austria\label{aff5}
\and
Department of Astrophysics/IMAPP, Radboud University, PO Box 9010, 6500 GL Nijmegen, The Netherlands\label{aff6}
\and
European Southern Observatory, Karl-Schwarzschild-Str.~2, 85748 Garching, Germany\label{aff7}
\and
Observatoire de Paris, Universit\'e PSL, Sorbonne Universit\'e, LERMA, 750 Paris, France\label{aff8}
\and
School of Physics and Astronomy, University of Nottingham, University Park, Nottingham NG7 2RD, UK\label{aff9}
\and
Space physics and astronomy research unit, University of Oulu, Pentti Kaiteran katu 1, FI-90014 Oulu, Finland\label{aff10}
\and
University Observatory, LMU Faculty of Physics, Scheinerstr.~1, 81679 Munich, Germany\label{aff11}
\and
Max Planck Institute for Extraterrestrial Physics, Giessenbachstr. 1, 85748 Garching, Germany\label{aff12}
\and
Aix-Marseille Universit\'e, CNRS, CNES, LAM, Marseille, France\label{aff13}
\and
Universiteit Gent, Department of Physics and Astronomy, Proeftuinstraat 86 N3, 9000 Ghent, Belgium
\label{aff14}
\and
Departamento de Fisica, Universidad de Cordoba, Campus de Rabanales, Edificio Albert Einstein, E-14071 Cordoba, Spain\label{aff15}
\and
School of Physics \& Astronomy, University of Southampton, Highfield Campus, Southampton SO17 1BJ, UK\label{aff16}
\and
INAF-Osservatorio di Astrofisica e Scienza dello Spazio di Bologna, Via Piero Gobetti 93/3, 40129 Bologna, Italy\label{aff17}
\and
INAF - Osservatorio Astronomico d'Abruzzo, Via Maggini, 64100, Teramo, Italy\label{aff18}
\and
Instituto de Astrof\'{\i}sica de Canarias, E-38205 La Laguna, Tenerife, Spain\label{aff19}
\and
Universidad de La Laguna, Dpto. Astrof\'\i sica, E-38206 La Laguna, Tenerife, Spain\label{aff20}
\and
Instituto de Astrof\'isica de Andaluc\'ia, CSIC, Glorieta de la Astronom\'\i a, 18080, Granada, Spain\label{aff21}
\and
Centro de Estudios de F\'isica del Cosmos de Arag\'on (CEFCA), Plaza San Juan, 1, planta 2, 44001, Teruel, Spain\label{aff22}
\and
ARAID Foundation, Avda. de Ranillas, 1-D, E-50018 Zaragoza, Spain\label{aff23}
\and
Leibniz-Institut f\"{u}r Astrophysik (AIP), An der Sternwarte 16, 14482 Potsdam, Germany\label{aff24}
\and
Universit\"at Innsbruck, Institut f\"ur Astro- und Teilchenphysik, Technikerstr. 25/8, 6020 Innsbruck, Austria\label{aff25}
\and
ESAC/ESA, Camino Bajo del Castillo, s/n., Urb. Villafranca del Castillo, 28692 Villanueva de la Ca\~nada, Madrid, Spain\label{aff26}
\and
INAF-Osservatorio Astronomico di Brera, Via Brera 28, 20122 Milano, Italy\label{aff27}
\and
IFPU, Institute for Fundamental Physics of the Universe, via Beirut 2, 34151 Trieste, Italy\label{aff28}
\and
INAF-Osservatorio Astronomico di Trieste, Via G. B. Tiepolo 11, 34143 Trieste, Italy\label{aff29}
\and
INFN, Sezione di Trieste, Via Valerio 2, 34127 Trieste TS, Italy\label{aff30}
\and
SISSA, International School for Advanced Studies, Via Bonomea 265, 34136 Trieste TS, Italy\label{aff31}
\and
Dipartimento di Fisica e Astronomia, Universit\`a di Bologna, Via Gobetti 93/2, 40129 Bologna, Italy\label{aff32}
\and
INFN-Sezione di Bologna, Viale Berti Pichat 6/2, 40127 Bologna, Italy\label{aff33}
\and
Dipartimento di Fisica, Universit\`a di Genova, Via Dodecaneso 33, 16146, Genova, Italy\label{aff34}
\and
INFN-Sezione di Genova, Via Dodecaneso 33, 16146, Genova, Italy\label{aff35}
\and
Department of Physics "E. Pancini", University Federico II, Via Cinthia 6, 80126, Napoli, Italy\label{aff36}
\and
INAF-Osservatorio Astronomico di Capodimonte, Via Moiariello 16, 80131 Napoli, Italy\label{aff37}
\and
Dipartimento di Fisica, Universit\`a degli Studi di Torino, Via P. Giuria 1, 10125 Torino, Italy\label{aff38}
\and
INFN-Sezione di Torino, Via P. Giuria 1, 10125 Torino, Italy\label{aff39}
\and
INAF-Osservatorio Astrofisico di Torino, Via Osservatorio 20, 10025 Pino Torinese (TO), Italy\label{aff40}
\and
Leiden Observatory, Leiden University, Einsteinweg 55, 2333 CC Leiden, The Netherlands\label{aff41}
\and
INAF-IASF Milano, Via Alfonso Corti 12, 20133 Milano, Italy\label{aff42}
\and
INAF-Osservatorio Astronomico di Roma, Via Frascati 33, 00078 Monteporzio Catone, Italy\label{aff43}
\and
INFN -- Sezione di Napoli, Via Cinthia 6, 80126, Napoli, Italy\label{aff44}
\and
Institute for Astronomy, University of Hawaii, 2680 Woodlawn Drive, Honolulu, HI 96822, USA\label{aff45}
\and
Dipartimento di Fisica e Astronomia "Augusto Righi" - Alma Mater Studiorum Universit\`a di Bologna, Viale Berti Pichat 6/2, 40127 Bologna, Italy\label{aff46}
\and
Institute for Astronomy, University of Edinburgh, Royal Observatory, Blackford Hill, Edinburgh EH9 3HJ, UK\label{aff47}
\and
European Space Agency/ESRIN, Largo Galileo Galilei 1, 00044 Frascati, Roma, Italy\label{aff48}
\and
Universit\'e Lyon 1, CNRS/IN2P3, IP2I Lyon, Villeurbanne, France\label{aff49}
\and
Universit\'e Lyon 1, CNRS/IN2P3, IUF, IP2I Lyon, Villeurbanne, France \label{aff50}
\and
Mullard Space Science Laboratory, University College London, Holmbury St Mary, Dorking, Surrey RH5 6NT, UK\label{aff51}
\and
Departamento de F\'isica, Faculdade de Ci\^encias, Universidade de Lisboa, Edif\'icio C8, Campo Grande, PT1749-016 Lisboa, Portugal\label{aff52}
\and
Instituto de Astrof\'isica e Ci\^encias do Espa\c{c}o, Faculdade de Ci\^encias, Universidade de Lisboa, Campo Grande, 1749-016 Lisboa, Portugal\label{aff53}
\and
Department of Astronomy, University of Geneva, ch. d'Ecogia 16, 1290 Versoix, Switzerland\label{aff54}
\and
Universit\'e Paris-Saclay, CNRS, Institut d'astrophysique spatiale, 91405, Orsay, France\label{aff55}
\and
Institut universitaire de France (IUF), 1 rue Descartes, 75231 PARIS CEDEX 05, France\label{aff56}
\and
INAF-Istituto di Astrofisica e Planetologia Spaziali, via del Fosso del Cavaliere, 100, 00100 Roma, Italy\label{aff57}
\and
Department of Physics, University of Oxford, Keble Road, Oxford OX1 3RH, UK\label{aff58}
\and
INAF-Osservatorio Astronomico di Padova, Via dell'Osservatorio 5, 35122 Padova, Italy\label{aff59}
\and
Universit\"ats-Sternwarte M\"unchen, Fakult\"at f\"ur Physik, Ludwig-Maximilians-Universit\"at M\"unchen, Scheinerstr.~1, 81679 M\"unchen, Germany\label{aff60}
\and
Institute of Theoretical Astrophysics, University of Oslo, P.O. Box 1029 Blindern, 0315 Oslo, Norway\label{aff61}
\and
Caltech/IPAC, 1200 E. California Blvd., Pasadena, CA 91125, USA\label{aff62}
\and
Jet Propulsion Laboratory, California Institute of Technology, 4800 Oak Grove Drive, Pasadena, CA, 91109, USA\label{aff63}
\and
School of Physics and Astronomy, Lancaster University, Lancaster, LA1 4YB, UK\label{aff64}
\and
Felix Hormuth Engineering, Goethestr. 17, 69181 Leimen, Germany\label{aff65}
\and
Technical University of Denmark, Elektrovej 327, 2800 Kgs. Lyngby, Denmark\label{aff66}
\and
Cosmic Dawn Center (DAWN)\label{aff67}
\and
Max-Planck-Institut f\"ur Astronomie, K\"onigstuhl 17, 69117 Heidelberg, Germany\label{aff68}
\and
NASA Goddard Space Flight Center, Greenbelt, MD 20771, USA\label{aff69}
\and
Aix-Marseille Universit\'e, CNRS/IN2P3, CPPM, Marseille, France\label{aff70}
\and
Universit\'e de Gen\`eve, D\'epartement de Physique Th\'eorique and Centre for Astroparticle Physics, 24 quai Ernest-Ansermet, CH-1211 Gen\`eve 4, Switzerland\label{aff71}
\and
Department of Physics, P.O. Box 64, University of Helsinki, 00014 Helsinki, Finland\label{aff72}
\and
Helsinki Institute of Physics, Gustaf H{\"a}llstr{\"o}min katu 2, University of Helsinki, 00014 Helsinki, Finland\label{aff73}
\and
Laboratoire d'etude de l'Univers et des phenomenes eXtremes, Observatoire de Paris, Universit\'e PSL, Sorbonne Universit\'e, CNRS, 92190 Meudon, France\label{aff74}
\and
SKAO, Jodrell Bank, Lower Withington, Macclesfield SK11 9FT, UK\label{aff75}
\and
Centre de Calcul de l'IN2P3/CNRS, 21 avenue Pierre de Coubertin 69627 Villeurbanne Cedex, France\label{aff76}
\and
University of Applied Sciences and Arts of Northwestern Switzerland, School of Computer Science, 5210 Windisch, Switzerland\label{aff77}
\and
Universit\"at Bonn, Argelander-Institut f\"ur Astronomie, Auf dem H\"ugel 71, 53121 Bonn, Germany\label{aff78}
\and
INFN-Sezione di Roma, Piazzale Aldo Moro, 2 - c/o Dipartimento di Fisica, Edificio G. Marconi, 00185 Roma, Italy\label{aff79}
\and
Dipartimento di Fisica e Astronomia "Augusto Righi" - Alma Mater Studiorum Universit\`a di Bologna, via Piero Gobetti 93/2, 40129 Bologna, Italy\label{aff80}
\and
Department of Physics, Institute for Computational Cosmology, Durham University, South Road, Durham, DH1 3LE, UK\label{aff81}
\and
Universit\'e C\^{o}te d'Azur, Observatoire de la C\^{o}te d'Azur, CNRS, Laboratoire Lagrange, Bd de l'Observatoire, CS 34229, 06304 Nice cedex 4, France\label{aff82}
\and
Universit\'e Paris Cit\'e, CNRS, Astroparticule et Cosmologie, 75013 Paris, France\label{aff83}
\and
CNRS-UCB International Research Laboratory, Centre Pierre Bin\'etruy, IRL2007, CPB-IN2P3, Berkeley, USA\label{aff84}
\and
Institute of Physics, Laboratory of Astrophysics, Ecole Polytechnique F\'ed\'erale de Lausanne (EPFL), Observatoire de Sauverny, 1290 Versoix, Switzerland\label{aff85}
\and
Dipartimento di Fisica - Sezione di Astronomia, Universit\`a di Trieste, Via Tiepolo 11, 34131 Trieste, Italy\label{aff86}
\and
Telespazio UK S.L. for European Space Agency (ESA), Camino bajo del Castillo, s/n, Urbanizacion Villafranca del Castillo, Villanueva de la Ca\~nada, 28692 Madrid, Spain\label{aff87}
\and
Institut de F\'{i}sica d'Altes Energies (IFAE), The Barcelona Institute of Science and Technology, Campus UAB, 08193 Bellaterra (Barcelona), Spain\label{aff88}
\and
Port d'Informaci\'{o} Cient\'{i}fica, Campus UAB, C. Albareda s/n, 08193 Bellaterra (Barcelona), Spain\label{aff89}
\and
European Space Agency/ESTEC, Keplerlaan 1, 2201 AZ Noordwijk, The Netherlands\label{aff90}
\and
Waterloo Centre for Astrophysics, University of Waterloo, Waterloo, Ontario N2L 3G1, Canada\label{aff91}
\and
Department of Physics and Astronomy, University of Waterloo, Waterloo, Ontario N2L 3G1, Canada\label{aff92}
\and
Perimeter Institute for Theoretical Physics, Waterloo, Ontario N2L 2Y5, Canada\label{aff93}
\and
Space Science Data Center, Italian Space Agency, via del Politecnico snc, 00133 Roma, Italy\label{aff94}
\and
Institute of Space Science, Str. Atomistilor, nr. 409 M\u{a}gurele, Ilfov, 077125, Romania\label{aff95}
\and
Dipartimento di Fisica e Astronomia "G. Galilei", Universit\`a di Padova, Via Marzolo 8, 35131 Padova, Italy\label{aff96}
\and
INFN-Padova, Via Marzolo 8, 35131 Padova, Italy\label{aff97}
\and
Instituto de F\'isica Te\'orica UAM-CSIC, Campus de Cantoblanco, 28049 Madrid, Spain\label{aff98}
\and
Institut de Recherche en Astrophysique et Plan\'etologie (IRAP), Universit\'e de Toulouse, CNRS, UPS, CNES, 14 Av. Edouard Belin, 31400 Toulouse, France\label{aff99}
\and
Universit\'e St Joseph; Faculty of Sciences, Beirut, Lebanon\label{aff100}
\and
Departamento de F\'isica, FCFM, Universidad de Chile, Blanco Encalada 2008, Santiago, Chile\label{aff101}
\and
Centro de Investigaciones Energ\'eticas, Medioambientales y Tecnol\'ogicas (CIEMAT), Avenida Complutense 40, 28040 Madrid, Spain\label{aff102}
\and
Niels Bohr Institute, University of Copenhagen, Jagtvej 128, 2200 Copenhagen, Denmark\label{aff103}
\and
Universidad Polit\'ecnica de Cartagena member of European University of Technology EUt+, Departamento de Electronica y Tecnolog\'ia de Computadoras, Plaza del Hospital 1, Cartagena, 30202, Spain\label{aff104}
\and
Institute of Space Sciences (ICE, CSIC), Campus UAB, Carrer de Can Magrans, s/n, 08193 Barcelona, Spain\label{aff105}
\and
Institut d'Estudis Espacials de Catalunya (IEEC),  Edifici RDIT, Campus UPC, 08860 Castelldefels, Barcelona, Spain\label{aff106}
\and
Astronomisches Rechen-Institut, Zentrum f\"ur Astronomie der Universit\"at Heidelberg, M\"onchhofstr. 12-14, 69120 Heidelberg, Germany\label{aff107}
\and
Center for Astrophysics and Cosmology, University of Nova Gorica, Nova Gorica, Slovenia\label{aff108}
\and
Department of Physics and Astronomy, University of British Columbia, Vancouver, BC V6T 1Z1, Canada\label{aff109}}    
   
%
%
%
%


%
%
\abstract{The long-standing timing problem in Fornax dwarf galaxy highlights an apparent mismatch between the observed locations of globular clusters (GCs) and their expected orbital decay through dynamical friction. Using the unprecedented statistics provided by \Euclid, we investigate whether this problem is specific to the Fornax dwarf galaxy or widespread among dwarf galaxies in the local Universe. We use \Euclid Early Release Observations of $\sim 4500$ GCs in dwarf galaxies in the Fornax and Perseus galaxy clusters and integrate their orbits including dynamical friction. We further reconstruct the Perseus GC population back to $z=3$ using realistic evolving dwarf galaxy potentials. We find that the timing problem affects $56\%$ and $35\%$ of dwarf galaxies in the Fornax and Perseus clusters, respectively, and remains after relaxing assumptions on GC distances, orbital eccentricities, and halo masses. Reconstructing the Perseus GC orbits back to $z=3$ places them at several kiloparsecs from their host centres, where conditions are unfavourable for massive cluster formation, and well beyond the GC formation regions predicted by cosmological simulations and traced by compact star-forming regions observed with the \emph{James Webb} Space Telescope. An ex situ origin may alleviate this discrepancy, but mergers alone cannot reproduce the observed GC populations, implying that a substantial fraction of GCs have formed in situ and survived dynamical friction. Our results thus point to the need for additional processes that modify GC orbital evolution and connect their compact formation sites at high redshift to the extended GC populations observed in the local Universe.}
%
%
%
%
\titlerunning{Globular cluster timing problem in local Universe dwarf galaxies}
\authorrunning{Boldrini et al.}
   
\maketitle
%
%
%
%
   
\section{\label{sc:Intro}Introduction}

The Fornax dwarf spheroidal (dSph) galaxy is an exceptional laboratory for investigating dark matter (DM) dynamics. Dwarf galaxies are among the most DM-dominated systems in the Universe, and their internal dynamics are largely controlled by their host DM halos \citep{Batta13,Walker13}. As one of the most massive satellites of the Milky Way (MW), Fornax dSph has a stellar mass of approximately $(2{-}4)\times10^{7}\,M_\odot$ \citep{Mateo98,Boer12}. It is also distinguished by its rich globular cluster (GC) system, hosting five confirmed GCs and possibly a sixth candidate, an unusually large population for a galaxy of this mass \citep{Mackey03,Boer16,Wang19,Forbes18}. Cosmological hydrodynamical simulations from the E-MOSAICS project further emphasise the rarity of this system, predicting that only $3\%$ of Fornax dSph analogues contain five or more GCs, while $35\%$ host no GCs at all \citep{Shao21}.

The presence of these old GCs (ages between 10 and 12\,Gyr) at galactocentric distances of the order of a kiloparsec gives rise to the long-standing `timing problem in Fornax dSph'. First formulated by \citet{Oh00}, the problem arises from the apparent inconsistency between the present-day locations of the GCs and their expected orbital decay due to dynamical friction. If the GCs formed near their current positions, they should have spiralled into the centre of Fornax dSph within only a few Gyr, significantly shorter than their inferred ages, potentially leading to the formation of a nuclear star cluster (NSC). However, no such massive NSC is observed. Dynamical friction occurs when a massive object moves through a background of lighter particles, such as DM particles and field stars, generating a gravitational wake that trails behind it \citep{Chandra43}. This overdensity exerts a drag force on the object, causing it to lose orbital energy and angular momentum and gradually sink toward the centre of its host galaxy. In the cuspy Navarro--Frenk--White (NFW) DM halos predicted by the cold dark matter (CDM) paradigm \citep{Navarro96b,NFW}, the corresponding orbital decay timescales at their current projected distances are typically estimated to be between 1 and 5 Gyr, much shorter than the ages of the GCs in the Fornax dSph \citep{Cole12,Sanchez06}. Under these conditions, the GCs are expected to merge in the central regions and form a massive NSC \citep{Tremaine76,Tremaine77,Oh00}. 

Historically, Fornax dSph has been considered a non-nucleated dwarf galaxy \citep{Sanchez19,Martocchia20}. Independently, the survival of its GCs at their observed galactocentric distances poses a long-standing challenge to theoretical expectations: \citet{Cole12} estimated that, in a cuspy DM halo, the probability that none of the GCs reaches the central region within 2 Gyr is less than $2\%$. However, the recently rediscovered sixth GC (GC6) is located remarkably close to the centre of Fornax dSph, at a projected distance of $\sim 0.27\,\mathrm{kpc}$ \citep{Wang19}. Given its relatively low mass ($\sim 10^{4}\,M_\odot$), dynamical friction is expected to be inefficient, making it difficult for GC6 to have migrated to its present location from large galactocentric distances. If its central location results from orbital decay, it would therefore need to have formed at a relatively small initial galactocentric distance. By contrast, the most massive clusters, such as GC3 and GC4, are still observed at substantially larger radii despite being expected to experience stronger dynamical friction and therefore to sink more rapidly than GC6. This apparent discrepancy between the observed distribution of the GCs in the Fornax dSph and the predictions of dynamical friction has been recognised for more than 25 years and has motivated a large body of theoretical work. Proposed solutions generally invoke either modifications to the internal structure of the DM halo or specific orbital histories of the GCs, with the common goal of reducing or counteracting the efficiency of dynamical friction.

One of the most extensively explored solutions to the Fornax dSph timing problem involves the internal structure of the DM halo itself \citep{Sanchez06,Inoue09,2018ApJ...868..134K,Boldrini19,Meadows20}, directly connecting it to the cusp-core problem in the $\Lambda$CDM paradigm (e.g. \citealt{Flores94,Moore94}; see \citealt{CDMreview,BoldriniReview} for reviews). In the standard paradigm, DM halos develop cuspy density profiles, in which dynamical friction remains highly efficient and drives massive GCs toward the galactic centres \citep{Tremaine76,Hernandez98}. In contrast, observations of galaxies and stellar kinematics in dwarfs have provided evidence for cored DM distributions \citep{Strigari06,Oh11,Walker11,Amorisco13,Oh15,Burkert15,Oman15,Santos20}. In such halos, dynamical friction is weakened and GCs can stall before reaching their galactic centre \citep{Goerdt06,Read06,Petts15,Meadows20}. Within CDM, cores may arise through baryonic feedback \citep{2012MNRAS.421.3464P,2014MNRAS.437..415D,2016MNRAS.456.3542T,Read16}, although the efficiency and ubiquity of this mechanism remain debated, while cores arise naturally in alternative DM scenarios such as self-interacting DM \citep{Kap16} and fuzzy DM \citep{Schive14}. Cored halos may also give rise to dynamical buoyancy, which can counteract GC orbital decay \citep{Cole12,Banik21,Bar21,2025arXiv251111804D}.

The absence of a common stalling radius for the five GCs in the Fornax dSph and the uncertain origin of DM cores within the CDM framework motivate alternative explanations for their long-term survival. One possibility is to increase the orbital decay timescales by assuming that the GCs formed at larger galactocentric distances than those observed today \citep{2009ApJ...699.1389C,Cole12,2016MNRAS.461.4335A,Boldrini19,Meadows20}. If sufficiently large, these initial radii can extend the dynamical-friction timescale beyond the age of the Universe, even within a cuspy halo. However, GC survival is highly sensitive to the assumed initial radius \citep{Sanchez22}, while the compact structure expected for high-redshift dwarf galaxies raises questions about whether GCs could have formed sufficiently far from their centres \citep{Leung20}. The low stellar mass of the metal-poor field population associated with the GCs in the Fornax dSph provides an additional constraint on such extended formation scenarios \citep{Larsen12}. These considerations naturally raise the possibility that some of the Fornax dSph GCs were accreted rather than formed in situ. Accreted GCs would experience dynamical friction within the Fornax dSph potential only after their accretion, reducing the time available for orbital decay. In support of this scenario, \citet{Shao21} found nearly equal fractions of in situ ($45\%$) and ex situ ($55\%$) GCs in Fornax dSph analogues from the E-MOSAICS simulations. Major mergers may additionally transfer angular momentum to the GC system and expand GC orbits \citep{Coleman04,Yozin12,Leung20}. An ex situ contribution could also help explain the unusually large mass of the GC system in the Fornax dSph relative to its metal-poor field-star population \citep{Larsen12}. An alternative scenario was proposed by \citet{Boldrini20,Gutcke24}, in which the Fornax dSph GCs formed within their own DM minihalos ($\sim 10^{7}\,M_\odot$). Their orbital evolution could dynamically heat the host DM halo and induce a cusp-to-core transformation, subsequently reducing dynamical friction, while the surrounding DM minihalos could protect the GCs against tidal disruption \citep{Boldrini20,Vitral22}.

\begin{table*}[t!]
\begin{center}
\caption{Statistics relevant to the GC timing problem in the Fornax and Perseus galaxy clusters.}
\begin{tabular}{cccccccccccccccc}
  \hline
  \hline\noalign{\vskip 2pt}
  & $M_{I_{\rm E}}$ & $N_{\rm GC}$ & $N_{\rm dw}$ & $N_{\rm dw + NSC}$ & $N_{\rm GC}^{\, \rm TP}$ & $N_{\rm dw}^{\, \rm TP}$ & $N_{\rm dw + NSC}^{\, \rm TP}$ & $f_{\rm GC}^{\, \rm TP}$ & $f_{\rm dw}^{\, \rm TP}$ & $f_{\rm dw + NSC}^{\, \rm TP}$ & $\tilde{f}_{\rm GC}^{\,\, \rm TP}$ & $\tilde{f}_{\rm dw}^{\,\, \rm TP}$ & $\tilde{f}_{\rm dw + NSC}^{\,\, \rm TP}$\\[2pt]
  \hline\noalign{\vskip 2pt}
  Fornax & \dots & 47 & 16 & 4 \\
  & $-8$ & 39 & 12 & 4 & 9 & 7 & 2 & 0.23 & \textbf{0.58} & 0.16 & 0.22 & \textbf{0.56} & 0.16\\
  & $-9$ & 16 & 9 & 2 & 7 & 6 & 2 & 0.44 & \textbf{0.67} & 0.22 & 0.41 & \textbf{0.64} & 0.2\\
  \hline\noalign{\vskip 2pt}
    Perseus & \dots & 6553 & 826 & 226 \\
  & $-8$ & 4487 & 749 & 181 & 398 & 288 & 76 & 0.1 & \textbf{0.38} & 0.1 & 0.08 & \textbf{0.35} & 0.09\\
  & $-9$ & 988 & 406 & 46 & 154 & 135 & 14 & 0.15 & \textbf{0.33} & 0.03 & 0.15 & \textbf{0.32} & 0.03\\
  \hline
\end{tabular}
\label{tab1}
\tablefoot{From left to right, the columns report the limiting magnitude threshold adopted for the GC sample, the number of GCs, the number of dwarf galaxies, and the number of dwarfs hosting an NSC in our sample. The much larger number of GCs in Perseus primarily reflects the substantially larger number of dwarf galaxies in the Perseus sample compared to Fornax. These three quantities are then repeated for the subset of objects exhibiting a timing problem (TP). We further report two types of fraction: the standard fraction $f$ and a weighted fraction $\tilde{f}$, computed for the number of GCs, the number of dwarf galaxies, and the number of dwarfs hosting an NSC that exhibit a timing problem. A dwarf galaxy is identified as hosting an NSC if it contains at least one GC with an observed projected radius $< 0.2\,\mathrm{kpc}$, which we classify as an NSC. A GC is considered to exhibit a timing problem if its infalling time is shorter than $10\,\mathrm{Gyr}$, while a dwarf galaxy is considered to have a timing problem if it hosts at least one such GC.}
\end{center}
\end{table*}

Additional solutions have focused on uncertainties in the total DM halo mass of Fornax dSph, as well as on the influence of its environment. Estimates of its halo mass span nearly an order of magnitude, ranging from $10^{9}\,M_\odot$ based on stellar kinematics \citep{2006A&A...459..423B,Errani18,Walker09,Wolf10} to $10^{10}\,M_\odot$ inferred from abundance-matching models \citep{Read19}. The role of the Galactic environment has also been examined. If Fornax dSph was originally substantially more massive before undergoing tidal stripping by the MW, the resulting lower central densities would reduce the efficiency of dynamical friction and increase the orbital decay timescales of its GCs. As a satellite of the MW, Fornax dSph evolves within the Galactic potential and may experience tidal perturbations during pericentric passages along its orbit \citep{Oh11,Boru22}. Although Galactic tides can modify the orbital properties of GCs, for example by increasing their eccentricities, their impact on the final orbital decay timescale appears to be secondary compared to the influence of the internal DM distribution of the host galaxy \citep{Boru22}. Tidal interactions may also reshape the DM halo itself and potentially reduce the central density of an initially cuspy profile. However, numerical studies suggest that tidal stripping primarily affects the outer regions of dwarf galaxies, while leaving the inner density profile largely intact \citep{Penarrubia08,DiCintio24,Battaglia15,Genina22}. This is particularly relevant for Fornax dSph, which currently resides at a large galactocentric distance ($\sim 149\,\mathrm{kpc}$) and follows a relatively low-eccentricity orbit around the MW \citep{Piet09,Dinescu04,Battaglia15,Lux10,Gaia18}. GC–GC interactions could in principle redistribute orbital energy, although GC–GC mergers appear to be rare \citep{Dutta20}.

The Fornax dSph timing problem remains a fundamental challenge for our understanding of dwarf galaxy dynamics and the nature of DM. In this context, the \Euclid mission provides an unprecedented opportunity to revisit this long-standing issue on a much larger scale, using a sample of dwarf galaxies and associated GCs that is orders of magnitude larger than previously available \citep{Euclid25}. The problem has been investigated most extensively in the Fornax dSph, although a smaller number of studies have considered other Local Group dwarfs, including Eridanus II and Andromeda XXV, or samples of dwarf spheroidals \citep{Sanchez06,Amorisco17,Contenta18,Sanchez22}. This focus on the Fornax dSph reflects in part its unusually rich GC system; comparable data sets have remained unavailable for dwarf galaxies beyond the Local Group. The Early Release Observations (ERO, \citealp{EROData}) by \Euclid in optical (VIS, \citealp{EuclidSkyVIS}) combined with near-infrared (NIR/NISP, \citealp{EuclidSkyNISP}) have fundamentally changed this situation. For the first time, they provide access to the same key observables that originally motivated the Fornax dSph study, namely the projected galactocentric distances and masses of GCs hosted by dwarf galaxies.

In this paper, we revisit the Fornax dSph timing problem in the local Universe using the \Euclid ERO sample of more than 6000 GCs hosted by over 800 dwarf galaxies in the Fornax and Perseus galaxy clusters. Our goal is to determine whether the timing problem is a unique feature of the Fornax dSph or a generic outcome of GC evolution in dwarf galaxies. To this end, we estimate GC orbital decay timescales using the classical dynamical friction framework and explore the impact of the main solutions proposed in the literature to mitigate dynamical friction. The paper is structured as follows. In Sect.~2, we present the timing problem in local Universe dwarf galaxies and explore the impact of different assumptions on GC orbital evolution. Section~3 investigates the connection between the present-day GC populations and their expected high-redshift distributions. In Sect.~4, we discuss mechanisms that may reduce or counteract dynamical friction. Finally, Sect.~5 summarises our main conclusions and future perspectives.

\section{Extending the Fornax dSph timing problem to local Universe dwarf galaxies}

Our approach combines the most recent observations of GCs in dwarf galaxies within the Fornax and Perseus galaxy clusters from the \Euclid ERO data with physically motivated mass models consistent with $\Lambda$CDM predictions. For each dwarf galaxy, we construct a mass model and initialise the GC system using the observed properties. We then evolve the GC orbits forward over $10\,\mathrm{Gyr}$, including dynamical friction, to investigate their long-term dynamical evolution and assess the presence of a timing problem. A detailed description of the \Euclid\ GC and dwarf galaxy samples, the adopted mass models, and the orbital integration procedure is provided in Appendix~\ref{Meth}. As a comparison, we also consider the Fornax dSph, adopting the GC masses from \citet{Boer16}, their projected galactocentric distances from \citet{Mackey03} and its stellar mass from \citet{Boer12}.

\begin{figure*}
    \centering
    \includegraphics[width=\linewidth]{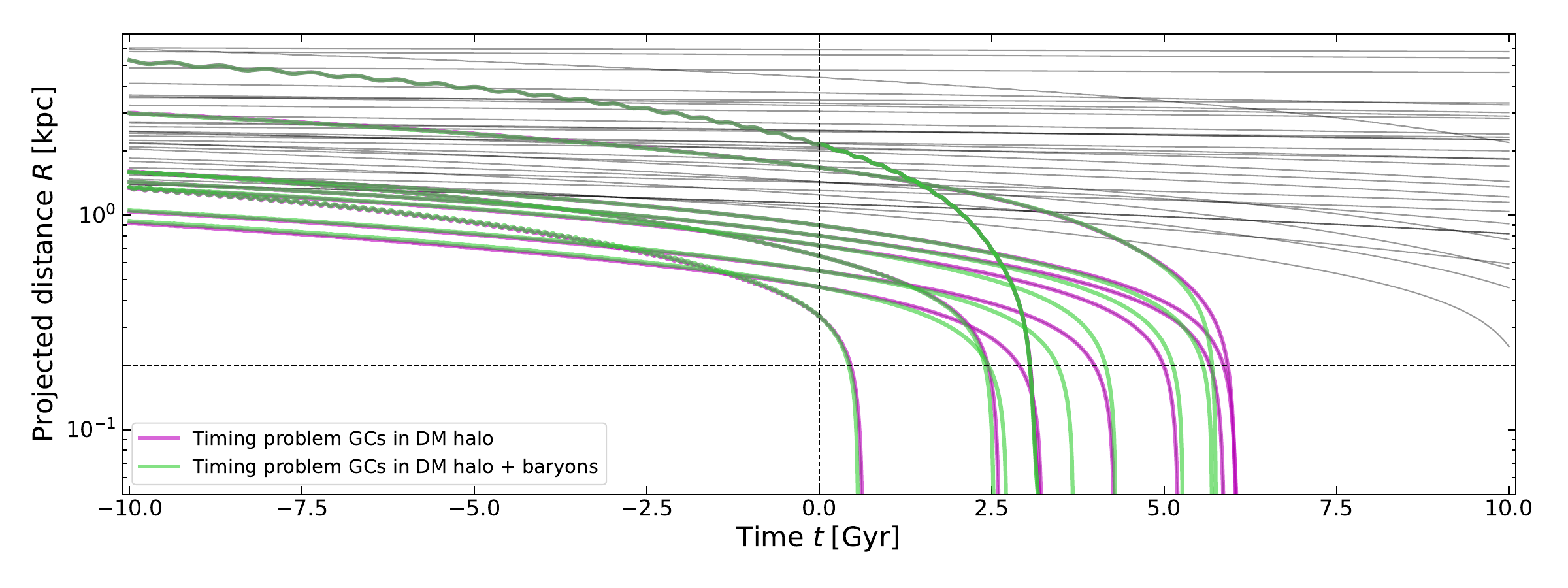}
    \caption{Orbital evolution of GCs in the Fornax galaxy cluster, assuming their present-day projected distance as the initial position on circular orbits ($e=0$), present-day GC masses, and a static dwarf galaxy potential derived from the observed stellar mass and calibrated using cosmological CDM simulations. Further details of the orbital integration procedure are provided in Appendix~\ref{Meth}. We consider here only GCs with absolute magnitudes brighter than $-8$. Negative time values correspond to past orbits, while positive values indicate future evolution. The horizontal black dashed line marks the GC--NSC boundary at $0.2\,\mathrm{kpc}$, as defined in this work. Coloured curves highlight GCs exhibiting a timing problem, i.e., their orbital apocentres, initialised at their present-day distances at $t=0$ (vertical dashed line), fall below $0.2\,\mathrm{kpc}$ within the following $10\,\mathrm{Gyr}$.}
    \label{fig0}
\end{figure*}

\subsection{Fornax dSph-like dwarfs in the local Universe}

Before revisiting the timing problem, we first aim to clarify how common dwarf galaxies such as Fornax dSph are in the local Universe. To this end, we select Fornax dSph analogues by imposing a stellar mass in the range $(2$--$8) \times 10^{7}\,M_\odot$, consistent with the observed stellar mass of the Fornax dSph, and consider GCs satisfying $M_{I_{\rm E}} < -8$. We identify 5 and 164 such galaxies in the Fornax and Perseus cluster samples, respectively, corresponding to approximately $42\%$ and $22\%$ of the dwarf galaxies in our selected samples. Among these Fornax dSph-mass dwarfs, 2 of the 5 galaxies in the Fornax cluster and 59 of the 164 galaxies in the Perseus cluster host an NSC, corresponding to approximately $40\%$ and $36\%$, respectively. Regarding their GC populations, 2 of the 5 Fornax dSph-mass dwarfs in the Fornax cluster and 70 of the 164 in Perseus host at least five GCs, corresponding to approximately $40\%$ and $43\%$, respectively. Thus, at fixed stellar mass, a GC population as rich as that of the Fornax dSph appears to be relatively common in both environments.

\subsection{A GC timing problem in the local Universe sample}

To identify which GCs exhibit a timing problem, we consider those whose apocentre falls below $0.2\,\mathrm{kpc}$ after $10\,\mathrm{Gyr}$ of orbital integration. By construction, all GCs considered here are currently located beyond this boundary, as objects observed within $0.2\,\mathrm{kpc}$ were excluded from the GC sample and classified as NSC candidates. Multiple candidates within this aperture are rare: none of the Fornax cluster dwarfs and only 10 of the 749 Perseus dwarfs host more than one. This criterion therefore identifies GCs expected to reach the central region of their host galaxy within the next $10\,\mathrm{Gyr}$ and potentially contribute to the formation of an NSC. Based on our GC--NSC boundary, we estimate that $24\%$ ($N=181$) and $33\%$ ($N=4$) of dwarfs in the Perseus and Fornax clusters, respectively, host an NSC (see Table~\ref{tab1}). Thus, the majority of dwarfs in both samples are non-nucleated while hosting GCs at projected galactocentric distances of up to several kpc (see Fig.~\ref{fig0}). Whether these systems also exhibit the dynamical timing problem observed in the Fornax dSph requires modelling the orbital evolution of their GCs, which we investigate below.

Figure~\ref{fig0} shows the orbits of the 39 GCs associated with dwarfs in the Fornax cluster, centred on their present-day galactocentric distance $R$, with backward and forward integrations performed both with and without the stellar component in the galactic potential. A GC is considered to be affected by the timing problem if its inspiral time from its present-day distance to 0.2 kpc is shorter than $10\,\mathrm{Gyr}$, while a dwarf galaxy is considered to have a timing problem if it hosts at least one such GC. All Fornax cluster GCs affected by the timing problem sink within $6$ Gyr, with $11\%$ sinking within the first $2$ Gyr. In comparison, for the Perseus cluster, $63\%$ ($23\%$) of the timing problem GCs sink within $6$ ($2$) Gyr. As expected, the inclusion of baryons in the galactic potential accelerates orbital decay, as higher central densities enhance dynamical friction. These infall times are short compared to the expected ages of GCs ($>10\,\mathrm{Gyr}$). For each sample, we quantify the incidence of the timing problem (TP) through the fraction $f^{\rm TP}$ of objects exhibiting a timing problem. We compute this fraction separately for individual GCs, dwarf galaxies hosting at least one timing-problem GC, and nucleated dwarf galaxies exhibiting a timing problem.

Overall, we find that $23\%$ (9) of GCs in Fornax cluster exhibit a timing problem, affecting $58\%$ (7) of dwarf galaxies in the cluster. In Perseus, $10\%$ (398) of GCs exhibit a timing problem, corresponding to $38\%$ (288) of dwarf galaxies. Once again, these results suggest that the environment plays a significant role in regulating the fraction of GCs affected by the timing problem. In summary, although only a relatively small fraction of individual GCs exhibits a timing problem, particularly in Perseus where the statistics are more robust, the fraction of affected dwarf galaxies is substantial. We also note that adopting a stricter magnitude threshold ($M_{I_{\rm E}} < -9$), thereby selecting preferentially more massive GCs for which dynamical friction is expected to be stronger, changes our results by only $13$--$16\%$. Thus, despite the expected stronger timing problem for a more massive GC population, our conclusions remain qualitatively unchanged (see Table~\ref{tab1}). 

To ensure the robustness of our results, we compute contamination-corrected fractions by assigning each \Euclid GC candidate a probability of being a background contaminant, quantified by $p_{\rm b} $. For a GC candidate with apparent magnitude \IE at a projected distance $R$ from its host dwarf galaxy, $p_{\rm b}$ is estimated from the surface density of background sources. We count sources located beyond $3R_{\rm e}$ from the dwarf galaxy with \IE-band magnitudes within $\pm0.1$ mag of \IE, and normalise this number by the corresponding area. Each candidate is then weighted by its probability of being a genuine GC associated with the host galaxy, defined as $w = 1 - p_{\rm b}$. All reported fractions are computed using these weights, thereby estimating the effective contribution of genuine GCs rather than raw candidate counts. For example, two candidates with probabilities of $0.6$ and $0.4$ correspond to an effective contribution of one genuine GC. We additionally compute the corresponding contamination-weighted fraction, denoted $\tilde{f}^{\rm TP}$. Accounting for these weights only marginally affects our results (see Table~\ref{tab1}).

Overall, our results reveal that the timing problem is present in the local Universe when statistically significant samples are analysed. Based on GCs in two independent galaxy clusters, we find that fractions $\tilde{f}_{\rm dw}^{\rm TP} = 0.56$ and $0.35$ of dwarf galaxies in the Fornax and Perseus clusters, respectively, exhibit a timing problem. Furthermore, a key result is that the majority of dwarfs exhibiting a timing problem do not host an NSC, with fractions as high as $84\%$ and $91\%$ in Fornax and Perseus, respectively. This significantly reinforces the timing problem, since no GC-origin object is observed at the galaxy centre, indicating that these GCs have not undergone the expected orbital decay.

\subsection{Robustness against the relaxation of major model assumptions}
\label{subsc:robustness}

As our results suggest the presence of a timing problem in dwarf galaxies in the local Universe, we investigate its robustness against the assumptions underlying the classical Fornax dSph timing problem. In particular, we assume that GCs lie at their projected galactocentric distances and follow circular orbits, and infer halo masses from the stellar-to-halo mass relation of \citet{2010ApJ...717..379B}. Because individual line-of-sight distances and proper motions are unavailable, we assess the motivation and impact of these assumptions in the following sections, including whether they provide conservative estimates or are justified statistically.

\begin{figure}[!t]
    \centering
    \includegraphics[width=\linewidth]{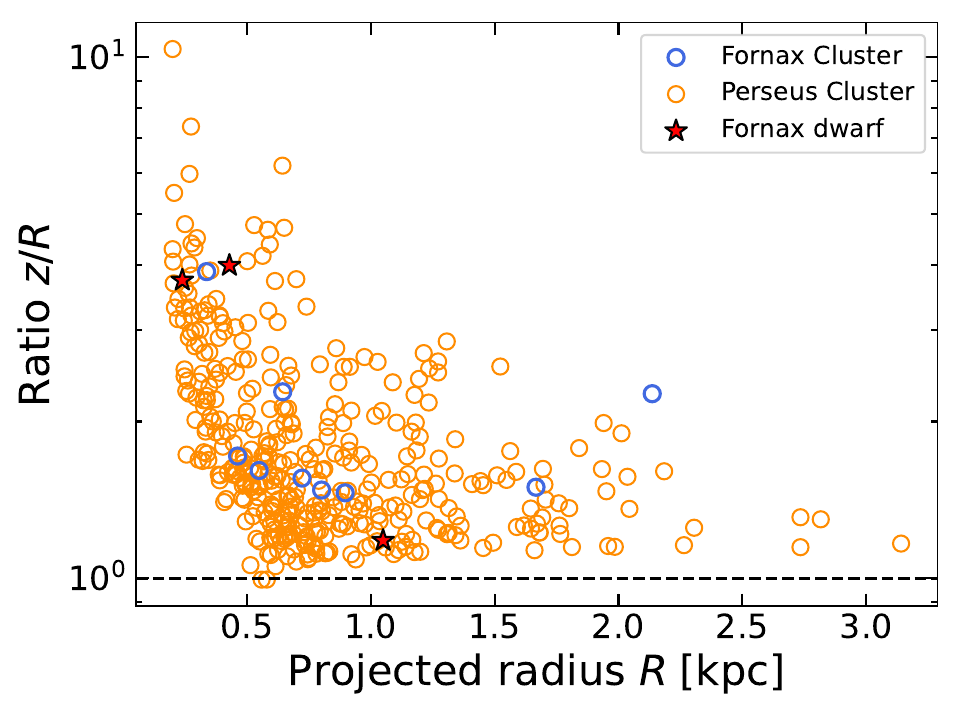}
    \caption{Required line-of-sight distance $z$ to resolve the timing problem as a function of projected galactocentric radius $R$ with $M_{I_{\rm E}} < -8$. The ratio $z/R$ represents the minimum additional distance along the line of sight needed for each GC to avoid reaching the central region ($<0.2\,\mathrm{kpc}$) within $10\,\mathrm{Gyr}$. Blue and orange circles correspond to GCs in the Fornax and Perseus clusters, respectively, while red stars indicate the GCs of the Fornax dSph. The horizontal dashed line marks $z/R = 1$.}
    \label{fig1}
\end{figure}

\subsubsection{Impact of line-of-sight distance uncertainties}

A first caveat of our modelling lies in the assumption that GCs start their orbital decay from their projected (2D) galactocentric distance, $R$. To account for projection effects, it has previously been proposed to introduce an artificial line-of-sight distance of $z = R/\sqrt{3}$ (line-of-sight distance between the GC and the sky-plane containing the centre of its host galaxy), which increases the true galactocentric distance to $1.15\,R$ \citep{Shao21}. In contrast, we estimate here the minimum line-of-sight distance required for each GC to avoid reaching the central region within $10\,\mathrm{Gyr}$ (i.e., such that its apocentre remains above $0.2\,\mathrm{kpc}$). Figure~\ref{fig1} shows that alleviating the timing problem through deprojection alone would require the present-day line-of-sight distance of every affected GC to be comparable to or larger than its projected radius ($z \gtrsim R$). Although possible for individual GCs, such a systematic configuration across dwarf galaxies in both environments appears highly implausible. Moreover, we find that $29\%$ of GCs exhibiting a timing problem would require extreme configurations with $z \gtrsim 2R$ (see Fig.~\ref{fig1}). For comparison, the two timing problem GCs in the Fornax dSph would require line-of-sight distances of approximately $2$ to $3$ times their projected radius. We therefore conclude that uncertainties in the 3D distances alone cannot resolve the timing problem.

\subsubsection{Impact of orbital eccentricity}

In our modelling, we initially assume circular orbits ($e=0$) for the GC orbital integrations. This assumption is, however, not fully realistic, since GCs are expected to follow eccentric orbits. For instance, GCs in the MW exhibit a mean eccentricity of $e = 0.52$ based on \textit{Gaia} data \citep{Gaia18}. To assess the impact of orbital eccentricity, we re-evaluate the timing problem by considering highly eccentric orbits ($e=0.9$), representing an extreme case. We initialised each GC at pericentre at its present-day radius, a survival-favouring choice designed to minimise the impact of dynamical friction. Figure~\ref{figA1} shows the orbital evolution of the 39 GCs associated with dwarf galaxies in the Fornax cluster, centred on their present-day galactocentric distance $R$, with forward integrations performed in a DM-only potential describing the host dwarfs. As expected, highly eccentric orbits yield longer infall times. These orbits reach larger radii, where the background density is lower (see Fig.~\ref{figA1}). Overall, we recover similar fractions of GCs and dwarf galaxies affected by the timing problem in both the Fornax and Perseus galaxy clusters.

\begin{figure}[!t]
    \centering
    \includegraphics[width=\linewidth]{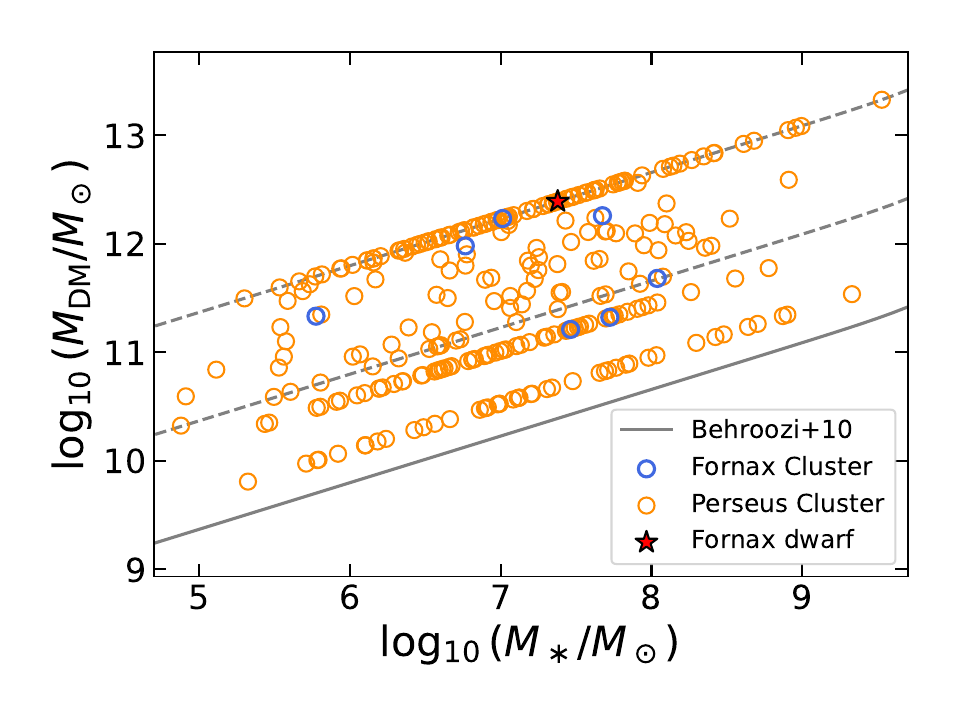}
    \caption{DM halo mass required to prevent the timing problem as a function of stellar mass for GCs with $M_{I_{\rm E}} < -8$. The grey line shows the stellar-to-halo mass relation from \citet{2010ApJ...717..379B}, while the dashed lines show the same relation shifted upward by factors of 10 and 100. Blue and orange circles correspond to dwarf galaxies in the Fornax and Perseus clusters, respectively, while the red star indicates the Fornax dSph. Each point represents the minimum halo mass required to keep the apocentre of timing problem GCs above the GC--NSC boundary.}
    \label{fig2}
\end{figure}

\begin{figure*}
    \centering
    \includegraphics[width=\linewidth]{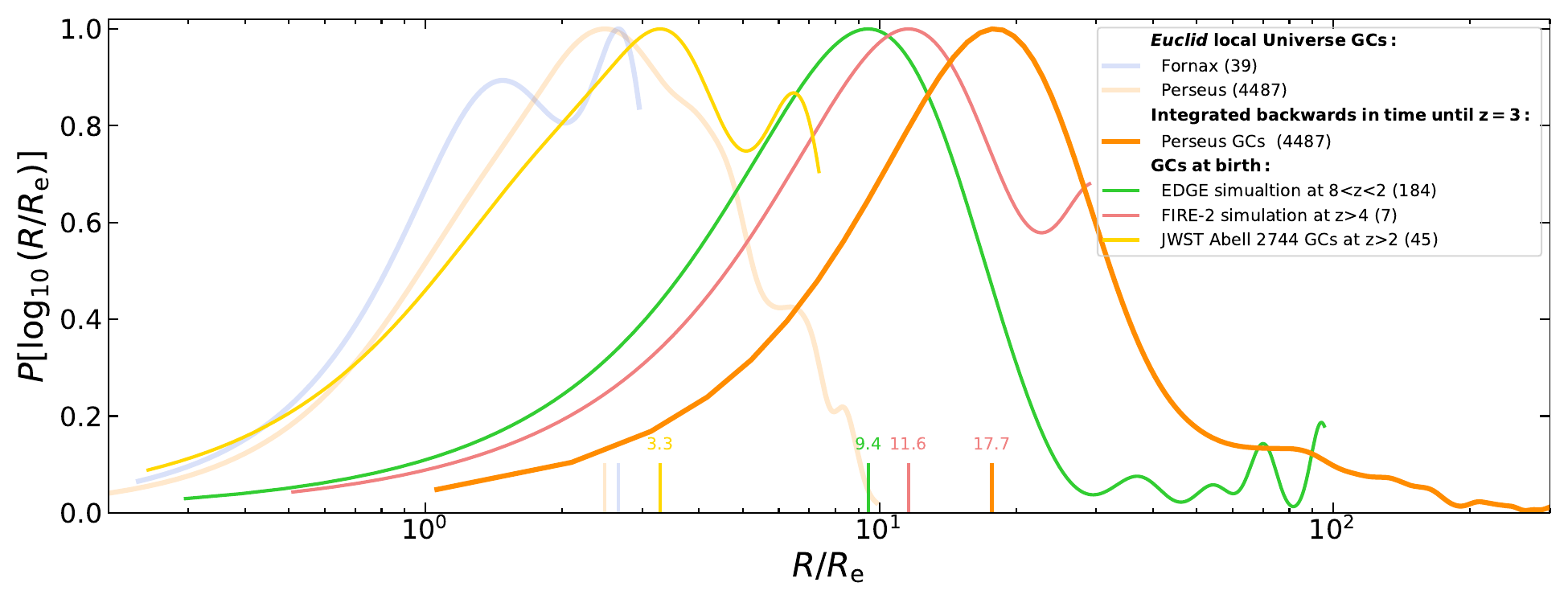}
    \caption{Probability density of GC projected distance divided by the effective radius $R_{\rm e}$ for a comparison between observed and simulated data. We estimate the radial distributions using Gaussian kernel density estimation. Vertical lines indicate the median radius of each distribution. The host stellar masses span $4.9 < \log_{10}(M_{\star}/M_\odot) < 9.6$ for Perseus and Fornax cluster dwarfs, $6.37 < \log_{10}(M_{\star}/M_\odot) < 11.12$ for JWST, and $4.59 < \log_{10}(M_{\star}/M_\odot) < 5.32$ for FIRE-2 simulation. The EDGE and FIRE-2 dwarfs are isolated systems, whereas the \Euclid dwarfs reside in galaxy-cluster environments. There is a significant tension between the backward-integrated positions of \Euclid Perseus GCs and the expected birth locations inferred from simulations, a discrepancy that is further exacerbated when considering JWST observations.}
    \label{fig3}
\end{figure*}

\subsubsection{Impact of dark matter halo mass uncertainties}

A final solution we investigate relies on invoking possible uncertainties in the DM halo masses of dwarf galaxies relative to the predictions of the CDM paradigm. Instead of assuming a fixed stellar-to-halo mass relation, we determine the minimum DM halo mass required for each dwarf galaxy to prevent the timing problem for its problematic GCs. Specifically, we compute the minimum halo mass such that the apocentre of each GC remains above the GC--NSC boundary at $0.2\,\mathrm{kpc}$. For each halo mass considered, we recalculate the NFW concentration using the $z=0$ mass–concentration relation of \citet{2014MNRAS.441.3359D}. For circular orbits, the analytical sinking-time estimate of \citet{TaffoniO3} becomes
\begin{equation}
\tau_{\rm DF} \simeq
\frac{0.6\,r^2 v_{\rm c}}{G M_{\rm GC}}
\left[\ln\left(1+\frac{M_{\rm DM}}{M_{\rm GC}}\right)\right]^{-1},
\end{equation}
where $v_{\rm c}$ is the circular velocity at the radius $r$. Over the halo and GC mass ranges considered here, the increase in $v_{\rm c}$ outweighs the logarithmic dependence on $M_{\rm DM}$. Thus, increasing the halo mass lengthens the GC sinking time.

Figure~\ref{fig2} shows that $62\%$ of timing problem GCs in timing problem dwarfs would require DM halos at least $10$ times more massive than those predicted by CDM. Furthermore, $37\%$ ($15\%$) of cases would require halos $50$ ($100$) times more massive. Therefore, resolving the timing problem in this framework would require unrealistically massive halos that are not expected within CDM. We also consider the specific case of the Fornax dSph, for which preventing the infall of its two problematic GCs would require a halo mass comparable to that of the MW (see Fig.~\ref{fig2}).

We conclude that, taken individually, these solutions are insufficient to resolve the timing problem. It is, however, worth exploring whether a combination of these effects could mitigate orbital decay over a Hubble time. Assuming that GCs start at a distance of $1.15\,R$ (i.e., $z = R/\sqrt{3}$) and follow eccentric orbits with $e = 0.52$, we reduce the number of GCs exhibiting a timing problem by approximately a factor of two (194 GCs). Nevertheless, we still find that $59\%$ of timing problem GCs in TP dwarfs require halos at least $10$ times more massive than CDM predictions, while $33\%$ ($13\%$) require halos $50$ ($100$) times more massive. These constraints are very similar to those obtained under our fiducial assumptions, again pointing toward unrealistic halo masses.

Overall, our results show that, while it is in principle possible to fine-tune the initial conditions to mitigate or even eliminate a fraction of timing problem cases, a robust core of systems remains difficult to reconcile with current theoretical expectations. This suggests that the timing problem cannot be fully resolved by adjusting initial conditions alone, but instead points toward a more fundamental tension in our understanding of GC dynamics within their host gravitational potentials.

\section{Discrepancy between high-redshift and local Universe GC distance distributions}

In order to provide new insights into the timing problem, historically investigated through the forward evolution of GC orbits, we adopt a complementary approach by integrating their trajectories backward in time within realistic dwarf galaxy potentials extracted from the hydrodynamical cosmological simulation TNG50~\citep{Nelson19b,Nelson19a,Pillepich19}. This allows us to better constrain the spatial distribution of \Euclid GCs at high redshift. As illustrated in Fig.~\ref{fig0}, backward orbital integrations effectively reverse the role of dynamical friction: instead of acting as an energy loss, it behaves as an energy gain. As a consequence, GCs migrate outward from their present-day positions, reaching galactocentric distances of $1$--$5\,\mathrm{kpc}$ at lookback times of $10\,\mathrm{Gyr}$. This motivates us to investigate the impact of dynamical friction on the expected spatial distribution of GCs at $z \sim 3$.

We consider the most massive galaxy cluster in the TNG50 simulation, which has a virial mass of $1.8 \times 10^{14}\,M_\odot$. This is less massive than the Perseus cluster, for which $M_{200}=1.2\times10^{15}\,M_\odot$ \citep{Aguerri20}. Within this halo, we select dwarf galaxies located inside the virial radius ($1198\,\mathrm{kpc}$), corresponding to the distance at which the enclosed density is 200 times the critical value, and with stellar masses in the range $10^{6}$--$10^{9.5}\,M_\odot$, consistent with the mass range of \Euclid dwarf galaxies. Among the 848 dwarfs identified in TNG50, we successfully match 660 systems to the 749 galaxies observed by \Euclid in Perseus, by comparing their present-day stellar masses and requiring an agreement in mass better than $5\%$. The matching is performed on a one-to-one basis by minimising stellar mass differences. We then construct time-evolving gravitational potentials that account for the evolution of dwarf galaxies within the TNG cluster environment, in particular through mass accretion and stripping processes. Specifically, \citet{Pillepich19} provide stellar masses and half-mass radii at multiple redshifts for all galaxies identified in the most massive cluster. Each dwarf galaxy is modelled using a \citet{Hernquist90} profile for its stellar component and an NFW profile \citep{NFW} for its DM halo. TNG50 provides the masses and half-mass radii for the dark matter and stellar components. We then computed the scale radii of the NFW and Hernquist profiles based on these half-mass radii. As in previous sections, we assume circular orbits initialised at the projected galactocentric distances observed by \Euclid in order to reconstruct their past evolution. This choice is not intended to represent the actual orbital distribution of GCs, which depends on their formation history, but rather to provide a limiting case that minimises radial orbital excursions. The reconstructed radii should therefore be regarded as lower limits, since introducing orbital eccentricity would generally lead to larger spatial displacements. 

Finally, each GC is integrated backward in time down to $z = 3$ within its matched TNG50 dwarf galaxy potential, including the effects of dynamical friction while assuming constant GC mass and size. This approximation is motivated by the relatively weak tidal fields of dwarf galaxies and the resulting limited tidal mass loss. Moreover, since GCs were likely more massive and compact in the past, adopting their present-day properties throughout the backward integration tends to underestimate the effect of dynamical friction, making this a conservative assumption. This methodology is applied exclusively to the Perseus cluster sample, since the Fornax cluster system does not provide sufficient statistics for a robust analysis.

\begin{figure}
    \centering
    \includegraphics[width=\linewidth]{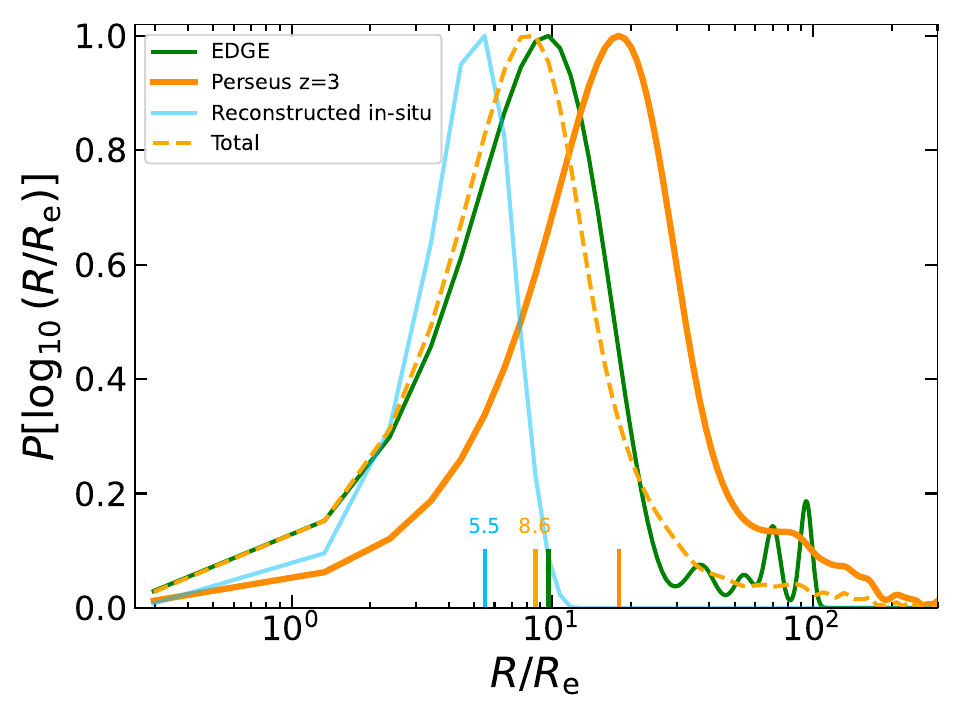}
    \caption{Probability density of GC projected distance divided by the dwarf galaxy effective radius $R_{\rm e}$. Unlike Fig.~\ref{fig3}, the distributions are evaluated on a common grid spanning the Perseus and EDGE samples.}
    \label{fig4}
\end{figure}

\subsection{\Euclid Perseus GC locations at $z=3$}

Figure~\ref{fig3} shows the probability density distribution of GC projected distance, $P[\log_{10}(R/R_{\rm e})]$, divided by the dwarf galaxy effective radius $R_{\rm e}$, for the \Euclid Perseus sample reconstructed at $z=3$, in comparison with high-resolution simulations and James Webb Space Telescope (JWST) observations. The 3D half-mass radius is estimated assuming $r_{\rm 1/2} = 0.015\,r_{200}$, where $r_{200}$ denotes the virial radius of the host dwarf galaxy \citep{2013ApJ...764L..31K}. We then converted it to the effective radius using $R_{\rm e}=0.75\,r_{1/2}$. We adopt this prescription rather than using the simulated half-light radius because, at early times, when dwarf galaxies undergo frequent mergers and star clusters are forming, their sizes can fluctuate substantially between consecutive simulation outputs. Local Fornax and Perseus GC systems display relatively concentrated distributions around $R/R_{\rm e}\simeq1$--$3$ (see light blue and orange curves in Fig.~\ref{fig3}). In contrast, backward integration of the Perseus GC system to $z=3$, using the observed projected GC distances without correcting for projection effects, leads to a significant shift of the distribution toward larger radii, with a peak at $R/R_{\rm e} \sim 18$, corresponding to a typical physical galactocentric distance of $4\,\mathrm{kpc}$. This choice is conservative, since deprojecting the GC positions would increase their inferred galactocentric distances and therefore shift the reconstructed high-redshift distribution toward even larger $R/R_{\rm e}$. This suggests that GCs currently observed in the inner regions would have been located at much larger galactocentric distances. Such large inferred birth radii are already difficult to reconcile with the physical conditions required for massive cluster formation. GCs are expected to form preferentially in regions where the gas density and pressure are sufficiently high \citep{Elmegreen97}, while the dense environments required for their formation can also lead to rapid cluster disruption \citep{Kruijssen15}. GC formation and survival are therefore expected to favour a restricted range of galactocentric radii. For comparison, we include results from the EDGE \citep{2025Natur.645..327T} and FIRE \citep{2023MNRAS.522.1800S} high-resolution simulations, which contain 184 and 7 GCs, respectively. The green and red curves, derived from EDGE ($2 < z < 8$) and FIRE-2 ($z > 4$), trace the spatial distribution of GCs at formation, with peaks around $R/R_{\rm e}\sim 9$ and $\sim 12$, respectively, corresponding to typical physical radii of $\sim 0.5$ and $\sim 0.6\,\mathrm{kpc}$. These distributions peak at smaller normalised radii than our reconstructed high-redshift distribution, although the significance of this difference is difficult to quantify given the uncertainties in the inferred effective radii.

Recent observations with JWST/NIRCam have provided data for 537 strongly magnified galaxies in the redshift range $0.7 < z < 10$ in the galaxy cluster field Abell~2744. \citet{2025MNRAS.537.2535C} identified and analysed 1956 compact stellar clumps in these fields using gravitational lensing with sizes ranging from $1$ to $500\,\mathrm{pc}$. These clumps are not necessarily individual proto-GCs, but can instead trace compact star-forming regions potentially hosting the formation of one or several star clusters. We therefore use them primarily as tracers of the spatial locations of cluster formation at high redshift. Clump sizes and fluxes were derived by fitting PSF-convolved elliptical 2D Gaussian profiles (following the method of \citeauthor{2025MNRAS.537.2535C} \citeyear{2025MNRAS.537.2535C}). Intrinsic effective radii ($R_{\rm eff}$) are PSF-deconvolved and corrected for lensing magnification, with upper limits assigned to unresolved clumps. Stellar masses were derived via SED fitting with Bagpipes (Bayesian Analysis of Galaxies for Physical Inference and Parameter EStimation; \citeauthor{Carnall2019} \citeyear{Carnall2019}), using BPASS v2.2.1 templates and exponential-declining star formation histories ($\tau= 1\,\mathrm{Myr}$, approximating a single burst), with free parameters including age, formed stellar mass, metallicity, dust attenuation, and ionisation parameter. Host galaxy properties were also obtained via SED fitting with Bagpipes, using the non-parametric continuity SFH model of \citet{Leja2019} with 10–14 age bins (depending on redshift) to constrain both recent ($<100\,\mathrm{Myr}$) and older ($>300\,\mathrm{Myr}$) star formation episodes. Stellar masses are corrected from magnification to obtain the intrinsic stellar mass of each clump and galaxy. To measure galactocentric distances of the clumps within their host galaxy, the intrinsic (source-plane) morphology of each galaxy is first reconstructed by directly inverting the lensing equation pixel by pixel. This reconstruction is performed without PSF deconvolution. However, the sharp NIRCam PSF does not significantly affect the global source-plane morphology. The reconstruction is therefore sufficiently reliable to identify the central clump, defined as the clump closest to the light barycentre. The same source-plane projection is then used to project the observed clump positions to their intrinsic positions and then compute the distance of each clump from their host galaxy centre, yielding its galactocentric distance. It should be noted, however, that identifying a well-defined centre is more robust for evolved, bulge-hosting galaxies (mostly $z<2.5$) than for young, strongly irregular high-redshift galaxies. We applied a series of selection criteria to this catalogue to retain only robust and physically meaningful sources. First, we selected objects with projected galactocentric distances in the range $0.2\,\mathrm{kpc} < R < 10\,\mathrm{kpc}$, excluding both NSCs and distant outliers. We then restricted the sample to high-redshift systems with $z > 2$. In addition, we imposed a cut on the effective radius, requiring $R_{\mathrm{eff}} \leq 40\,\mathrm{pc}$, thereby removing overly extended structures unlikely to correspond to compact star-forming clumps or proto-GC candidates. We further selected systems with masses above $6\times10^6\,M_\odot$, restricting the sample to massive compact star-forming regions. Given their high masses, these systems are not interpreted as individual proto-GCs, but rather as regions potentially hosting the formation of one or several clusters. The resulting JWST sample with 45 objects at $z>2$ shows an even stronger discrepancy, as the peak of the distribution ($R/R_{\rm e} \sim 3$) lies very close to the present-day \Euclid distribution (see yellow curve in Fig.~\ref{fig3}).

Overall, these results reveal a significant tension between the backward-integrated positions of \Euclid Perseus GCs and the birth locations inferred from both cosmological simulations and JWST observations. We therefore emphasise that the primary challenge is not merely to resolve the classical GC timing problem itself, which may naturally disappear once the full orbital evolution of GCs is properly accounted for, but rather to establish a consistent connection between the high-redshift Universe and the GC populations observed in the local Universe. In this context, the timing problem should instead be regarded as only the tip of the iceberg, namely the visible manifestation of a broader and more fundamental issue related to the long-term orbital evolution, migration, and survival of GCs across time. Motivated by this discrepancy presented in Fig.~\ref{fig3}, we explore scenarios that could reconcile these contrasting spatial distributions at high redshift. We emphasise that our modelling probably underestimates the impact of dynamical friction due to our assumptions of circular orbits and constant GC mass and size, making this tension potentially even more severe. In the following, we investigate the realism and implications of two scenarios within the $\Lambda$CDM framework. We note, however, that their validity may be limited in alternative DM models such as warm DM or self-interacting DM and fuzzy DM, where differences in hierarchical structure formation, DM distribution, and dynamical friction could significantly alter the predicted GC spatial distributions.

\subsection{Scenario 1: A predominance of ex situ GCs}

A first scenario that naturally emerges is a survivorship bias inherent to observing GCs only at the present day. The observed GC population represents only the GCs that have survived until $z=0$. If a non-negligible fraction of the initial GC population, particularly the in situ component, has either been disrupted by tidal effects and two-body
relaxation or migrated towards the centre of its host galaxy through dynamical friction, the present-day population may not be representative of the initial GC distribution. We therefore investigate whether the absence of such a primordial in situ population could reconcile the discrepancy between the backward-integrated \Euclid distributions and the expected GC birth distributions.

A first difficulty immediately emerges. Simulations predict that most GCs form at normalised radii around $R/R_{\rm e}\sim 9$--$12$, whereas our backward integrations suggest typical birth radii almost twice as large ($R/R_{\rm e}\sim 18$ in Fig.~\ref{fig3}). The discrepancy becomes even more severe when considering JWST observations, in which compact cluster-forming regions peak around $R/R_{\rm e}\sim 3$. This implies that neither simulations nor observations support the formation of GCs at the large radii inferred from our backward integrations. Consequently, the present-day GC population would necessarily have to be largely dominated by ex situ GCs. Since GCs cannot realistically form at such large radii, the only remaining possibility is that they formed closer to the centres of other dwarf galaxies and were later accreted through mergers. Such a scenario is nevertheless rather extreme, since it implicitly assumes that the majority of the original in situ population either disappeared or migrated toward the centres of dwarf galaxies, leading to the formation of NSCs. 

In order to quantify how extreme this scenario is, we estimated the missing in situ population required to reproduce the radial peak predicted by the EDGE simulation using the backward-integrated \Euclid Perseus sample shown in Fig.~\ref{fig3}. We chose to calibrate this reconstructed population on the EDGE simulation because it provides the best statistics among the available data sets, with a sample of 184 GCs. The goal is to determine the number of missing in situ GCs that must be added to the Perseus sample at $z=3$ in order to recover the radial distribution predicted by EDGE, in particular the location of the peak. To achieve this, we introduced a synthetic in situ population drawn from a Gaussian distribution centred on the EDGE peak, with a fixed dispersion of $0.2\,\mathrm{kpc}$. This choice effectively restricts GC formation to within $\sim 1\,\mathrm{kpc}$ from the galaxy centre. The number of added GCs is then iteratively adjusted until the peak positions agree within a tolerance of $0.01\,\mathrm{kpc}$. Figure~\ref{fig4} shows the probability density distribution of projected GC distances for both the reconstructed in situ population and the total population (reconstructed in situ + backward-integrated Perseus sample at $z=3$). This procedure reveals that at least $\sim 9000$ in situ GCs are required to realign the distributions, corresponding to nearly twice the number of observed \Euclid Perseus clusters (4487). The reconstructed in situ population peaks around $5.5\,R_{\rm e}$, in good agreement with both simulations and JWST observations. Our results therefore imply that an extremely large fraction of the primordial GC population, of the order of $\sim 2/3$, must have disappeared by $z=0$.

To further emphasise how extreme this requirement is, we computed the orbital evolution of GCs initialised at $z=3$ in all dwarf galaxies identified in the TNG50 cluster, adopting an initial radius of $r=5.5\,R_{\rm e}$, corresponding to the peak of the reconstructed in situ distribution. The orbits of $10^5\,M_\odot$ GCs were then integrated forward to $z=0$ within the evolving dwarf potentials. We find that, in $74\%$ of the dwarfs, all GCs starting within $5.5\,R_{\rm e}$ end up below $0.2\,\mathrm{kpc}$ at $z=0$, corresponding to our adopted GC--NSC transition radius. This result confirms that such an initial distribution naturally leads to the inspiral of a large fraction of the reconstructed population of $\sim 9000$ GCs. On average, this corresponds to roughly $\sim 10$ GCs per dwarf at $z=3$ having a high probability of sinking toward the centre within a Hubble time and potentially contributing to NSC formation, although some may instead be disrupted or displaced from their host galaxy during merger events \citep{Kruijssen15}. Observationally, however, only $24\%$ of Perseus dwarfs host an NSC. This discrepancy therefore further strengthens the conclusion that such a scenario is unlikely.

In addition, the full assembly history of the 660 dwarf galaxies identified in the TNG50 cluster can be reconstructed. Whenever a merger occurred, we identified the most massive satellite galaxy involved in the interaction, corresponding to the ``next progenitor'' in the TNG50 merger trees. We find that $67\%$ of the dwarfs experienced no resolved mergers with galaxies more massive than $10^6\,M_\odot$ in stellar mass. This result is limited by the resolution of the merger trees and does not rule out contributions from merger-triggered GC formation \citep{Lahen20,Lahen22}. This result directly contradicts a scenario in which the GC population is predominantly formed ex situ. Furthermore, the $33\%$ of dwarfs that did experience mergers could collectively contribute only $\sim 583$ GCs, compared to the $\sim 4000$ GCs observed by \Euclid. The total number of GCs is estimated assuming a linear proportionality between the GC population and the DM mass of each dwarf galaxy, $N_{\mathrm{GC}} \propto M_{\mathrm{DM}}$. We adopt an optimistic high-redshift scaling relation of $M_{\mathrm{GC}}/M_{\mathrm{DM}} = 10^{-3}$ following \citet{2019MNRAS.488.5409C}, while local observational constraints typically favour lower values in the range $10^{-5}$--$10^{-4}$. Although the specific assembly history of the TNG50 cluster may differ from that of Perseus, it nevertheless appears highly implausible that mergers alone could increase the GC population by an order of magnitude. Overall, these results strongly indicate that the contribution of the in situ population is essential and that present-day GC systems are most probably composed of a mixture of in situ and ex situ GCs. Taken together, all these elements suggest that a scenario dominated by ex situ GCs is unlikely within the standard CDM framework.

\subsection{Scenario 2: Counteracting dynamical friction}

The failure of a predominantly ex situ scenario implies that a substantial in situ GC population must survive from high redshift to the present day. This requires additional mechanisms capable of reducing dynamical friction or counteracting the resulting orbital decay. In Scenario~1, GCs born within $\sim 5.5\,R_{\rm e}$ generally sink below $0.2\,\mathrm{kpc}$ by $z=0$ in our TNG50 dwarf sample. Since the compact star-forming regions traced by JWST peak at even smaller radii ($\sim 3.3\,R_{\rm e}$), preserving an in situ GC population formed at such locations would require an even stronger suppression of orbital decay.

We can obtain a rough estimate of the magnitude of the required effect by introducing an effective dynamical-friction timescale, $D\,t_{\rm df}$. We integrate the Perseus GCs backward in time and determine when their radial distribution best matches the GC birth distribution predicted by the EDGE simulations. We find that this occurs at $z=1.7$ rather than at $z=3$, corresponding to an effective delay factor $D\simeq 1.16$. Thus, increasing the dynamical-friction timescale by $\sim 16\%$ already produces a significant delay in the predicted orbital evolution. The peak of the backward-integrated \Euclid distribution shifts from $\sim 4\,\mathrm{kpc}$ at $z=3$ to $\sim 3\,\mathrm{kpc}$ at $z=1.7$, but remains substantially larger than the expected in situ GC formation radii, so this modest rescaling does not resolve the spatial discrepancy.

Another striking feature is that the \Euclid GC distribution at $z=0$ and the distribution of compact star-forming regions traced by JWST at $z>2$ peak at similar normalised radii, around $\sim 2$--$4\,R_{\rm e}$. Galaxies are nevertheless expected to grow cosmologically, with effective radii evolving on average as $R_{\rm e}\propto(1+z)^{-1.1}$ \citep{2014ApJ...788...28V,2015ApJS..219...15S}. If GC systems were unaffected by the evolution of their host galaxies, one would therefore expect $R/R_{\rm e}$ to decrease with cosmic time. The similarity of the two distributions instead suggests that the characteristic locations of GC formation at high redshift and of surviving GC populations at $z=0$ scale approximately with the size of their host galaxies. This disfavours strong differential radial migration and suggests that dynamical friction cannot dominate the long-term evolution of the bulk of massive GCs. This argument is particularly relevant for dwarf galaxies, since $67\%$ of systems in the most massive TNG50 galaxy cluster experience no significant mergers after $z=3$. GCs must therefore remain relatively close to their birth locations to preserve the observed normalised radial distributions over time.

\section{Discussion}

In the following, we discuss several candidate mechanisms that could either directly reduce the efficiency of dynamical friction or counteract the orbital decay induced by it, and assess their potential to alleviate the tension highlighted by our results.

\subsection{Intrinsic reduction of dynamical friction}

Several mechanisms have been proposed that can intrinsically reduce the efficiency of dynamical friction by modifying either the underlying DM distribution or the global gravitational response of dwarf galaxies. Among the most commonly discussed candidates are DM mass loss, DM cores, and dynamical buoyancy within such cores.

In the standard hierarchical framework, galaxies are expected to grow through mergers and accretion \citep{White78}. However, this picture can be significantly altered in dense environments such as galaxy clusters, where strong tidal interactions may efficiently strip mass from satellite dwarf galaxies. This is particularly relevant for the \Euclid dwarf sample studied here, which resides in a cluster environment. As a consequence, three broad evolutionary scenarios can be distinguished for dwarf halos: constant mass, halo growth, and halo mass loss. Figure~\ref{fig5} illustrates the orbital evolution of GCs under these different assumptions. In the constant-mass case, GCs remain confined within a relatively narrow radial range and mainly experience the gradual inward migration expected from dynamical friction. In the evolving-potential model, we integrate the GC orbits backward while updating the host halo mass according to its TNG50 assembly history (see orange curve in Fig.~\ref{fig5}). At earlier times, the halo was less massive and its potential shallower. Consequently, the reconstructed GC orbits reach larger galactocentric distances at higher redshift.

Conversely, halo mass loss can induce an orbital expansion of GCs that initially formed in the inner regions of their host galaxies. As the dwarf galaxy progressively loses DM through tidal stripping, the shallowing of the gravitational potential causes the orbits of GCs that remain bound to the host to expand toward larger galactocentric distances (Fig.~\ref{fig5}). Our modelling does not explicitly account for the possible stripping of GCs that become unbound during this process. However, once the halo mass evolution stabilises, dynamical friction becomes efficient again and gradually drives GCs back toward the inner regions of the galaxy. Overall, these results demonstrate that the cosmological evolution of the host halo potential can significantly modify the inferred birth locations of present-day GCs. Although halo mass loss may therefore contribute to orbital expansion and partially counteract GC inspiral, our results indicate that this mechanism alone is insufficient to explain the observed distributions. Indeed, the cosmological evolution of dwarf galaxy masses is already included in our orbital integrations, yet the tension between backward-integrated \Euclid GCs and the expected GC birth distribution remains.

Another possibility is the presence of central DM cores. In the standard CDM framework, DM halos are expected to develop cuspy density profiles that diverge toward the centre. However, numerous observational studies have suggested that some galaxies instead host central cores with nearly constant-density inner profiles \citep{2001AJ....122.2381M,Oh15,Oman15,Santos20}. Such cores can naturally reduce the efficiency of dynamical friction by lowering the central density of DM. In addition, DM cores are expected to induce a phenomenon known as core stalling, in which the orbital decay of a perturber strongly slows down or even ceases once it approaches the core radius \citep{Read06,2011MNRAS.416.1181I,Cole12,2019ApJ...877..133D}. This mechanism has been extensively discussed as a possible solution to the long-standing timing problem of the Fornax dSph. In particular, several studies have argued that cores of order $\sim 1\,\mathrm{kpc}$ are required to prevent the inspiral of the Fornax dSph GC population \citep{Goerdt06,Sanchez06,Leung20}. The physical origin of such cores in the CDM framework nevertheless remains highly debated. A large number of hydrodynamical simulations have linked core formation to bursty stellar feedback processes \citep{2012MNRAS.421.3464P,2014MNRAS.437..415D,2016MNRAS.456.3542T}. In particular, repeated supernova-driven gas outflows may transfer energy to the DM component and flatten the inner density profile. It has also been suggested that sustained late-time star formation is necessary to maintain these cores over a large fraction of the age of the Universe \citep{2019MNRAS.484.1401R,2025MNRAS.536..314M}. However, recent simulations have highlighted a far more complex picture. The EDGE simulations presented by \citet{2025MNRAS.536..314M} show that DM core formation critically depends on the timing of star formation relative to cosmic reionization. Similarly, the FIRE-3 simulations including AGN feedback by \citet{2025MNRAS.540.1928K} indicate that the interaction between AGN activity and cosmic rays may paradoxically favour the reformation of cuspy profiles by suppressing late-time star formation. Analytical models further suggest that AGN energetics could be particularly efficient in the dwarf galaxy regime compared to stellar feedback alone \citep{2017ApJ...839L..13S,2018MNRAS.473.5698D}. Yet the impact of AGN feedback in dwarf galaxies is itself expected to be highly stochastic and strongly dependent on uncertain black hole seeding prescriptions, with some dwarfs potentially hosting no central black hole at all. Conversely, other numerical studies find little or no correlation between stellar feedback and core formation. For instance, the LYRA simulations presented by \citet{Gutcke22} and \citet{2026MNRAS.548ag709S} report no clear connection between star formation activity and the emergence of DM cores, in agreement with the results of \citet{2019MNRAS.486.4790B}, who instead find the persistence of cuspy profiles or even halo contraction. The fiducial EAGLE model remains cuspy, although core formation depends on the star-formation threshold \citep{2019MNRAS.488.2387B}.

Overall, the strong discrepancies between current hydrodynamical simulations, combined with the sensitivity of the results to numerical implementations and feedback prescriptions, indicate that DM core formation within the $\Lambda$CDM framework remains fundamentally uncertain. In particular, there is currently no robust prediction for the characteristic size of DM cores within the $\Lambda$CDM framework. Besides stellar and AGN feedback, galaxy mergers have also been suggested as a possible mechanism for flattening the inner DM density profile. However, the resulting cores appear to remain relatively modest in size. Using merger simulations of cuspy CDM halos ($\gamma > 1$) in dwarfs, \citet{2010ApJ...725.1707G} found that merger-induced cores typically do not exceed $\sim 300\,\mathrm{pc}$, substantially smaller than the $\gtrsim 1$--$1.5\,\mathrm{kpc}$ cores generally required to efficiently suppress dynamical friction in systems such as the Fornax dSph. The inspiral of GCs and black holes can heat the DM halo and promote core formation, with an efficiency that depends on their number and masses \citep{Sanchez06,2010ApJ...725.1707G,Cole12,Orkney21,Partmann23}.

An even more intriguing phenomenon associated with DM cores is dynamical buoyancy. First identified by \citet{Cole12}, this effect occurs when massive objects, such as GCs, orbiting within a DM core begin to migrate outward instead of inward. In this regime, dynamical friction not only becomes inefficient, but may even reverse sign. At first sight, dynamical buoyancy appears to provide an extremely promising mechanism for preventing GC inspiral and preserving extended in situ GC populations. However, recent work by \citet{2025arXiv251111804D} suggests that buoyancy only occurs for a restricted class of dynamically unstable core profiles, occupying a much narrower parameter space than that of large stable cores. Moreover, these authors demonstrate that this dynamical friction behaviour is not uniquely tied to a specific density slope, further complicating the interpretation. Therefore, although dynamical buoyancy constitutes one of the most efficient known mechanisms for counteracting orbital decay, its viability ultimately depends on the existence of large DM cores whose formation and stability remain highly uncertain within the standard CDM framework.

\subsection{Friction-counteracting mechanisms}

In addition to processes that intrinsically reduce dynamical friction through modifications of the DM distribution, several mechanisms may instead counteract GC orbital decay through dynamical perturbations, stochastic heating, or environmental effects. Among the most relevant candidates are dwarf galaxy mergers, DM subhalo interactions, and non-spherical DM halos.

In our model, the time evolution of the DM halo mass and scale radius already accounts for the global evolution of the host potential, including the averaged effect of hierarchical assembly. However, individual merger events are not explicitly modelled. As a consequence, transient perturbations associated with mergers are absent from our orbital integrations, despite their potentially important impact on GC dynamics. Depending on the geometry and mass ratio of the interaction, mergers can either contract or expand GC orbits through violent gravitational perturbations \citep{2009ApJ...699L.178N}. Such merger-driven orbital expansion could therefore contribute to maintaining GCs at large galactocentric radii and help alleviate the timing problem identified in our backward integrations.

Although major mergers between dwarf galaxies become relatively rare after $z\sim 3$, minor interactions may still play an important role in shaping GC orbital evolution over cosmic time. In particular, repeated gravitational perturbations induced by mergers may inject orbital energy into GCs and partially counterbalance the inward migration expected from dynamical friction. The CDM paradigm predicts the existence of a very large population of DM substructures within galactic halos \citep{2008MNRAS.391.1685S,2008Natur.454..735D}. As DM halos grow hierarchically through the continuous accretion of smaller halos, these subhalos interact gravitationally with the various components of galaxies before eventually being disrupted. It has been estimated that dwarf halos of mass $\sim 10^9$--$10^{10}\,M_\odot$ may accrete between $\sim 10$ and $\sim 14$ subhalos with mass ratios $10 < M_{\rm host}/M_{\rm sub} < 100$ throughout their assembly history \citep{2008MNRAS.388.1792N}. These repeated interactions can effectively be interpreted as a sequence of minor mergers capable of continuously perturbing the host galaxy. Recent studies have shown that subhalo interactions can dynamically heat stellar systems through stochastic energy injection, producing a gradual and self-similar expansion of the stellar distribution \citep{2026MNRAS.546f2013V}. In particular, subhalo crossings have been proposed as a mechanism capable of displacing central black holes from galaxy centres through repeated dynamical perturbations \citep{2020MNRAS.495L..12B}. By analogy, the same mechanism may also dynamically heat GC systems and counteract orbital decay. Applied to our framework, such stochastic heating processes may naturally contribute to maintaining GCs at larger radii than predicted by standard dynamical friction models.

Another mechanism that could naturally reduce the efficiency of dynamical friction is the non-sphericity of the host DM halo \citep{2011MNRAS.415L..69J}. Both simulations and observations have long established that DM halos are not simply spherical systems \citep{2016MNRAS.462..663B,2016PASJ...68...97S,2019MNRAS.490.4877P,2013MNRAS.431.1143D,2023MNRAS.525.3516O}. Instead, they generally exhibit triaxial shapes characterised by three distinct principal axes of different lengths. This triaxiality naturally emerges from the complex anisotropic gravitational interactions governing halo formation and hierarchical assembly. In such non-spherical systems, the orbital evolution of satellites and GCs can differ significantly from the classical spherical case. In particular, \citet{2002MNRAS.333..779P} showed that dynamical friction in flattened DM halos becomes strongly anisotropic, with the orbital decay timescale depending sensitively on the inclination and orientation of the orbit. Satellites on polar or highly inclined orbits can, in particular, survive significantly longer than in the classical spherical case. \citet{2002MNRAS.333..779P} further found that the range of satellite survival times in flattened halos can be up to $\sim 100\%$ more than in spherical halos, highlighting the major impact of halo geometry on orbital evolution. This effect is particularly relevant for our study because all orbital integrations presented in this work assume spherical DM potentials. If real dwarf halos are flattened or triaxial, the efficiency of dynamical friction could therefore be substantially overestimated in our model. In that case, non-spherical potentials may naturally help prevent the rapid inward migration of GCs toward the galaxy centre and contribute to preserving extended in situ populations.

Overall, all the friction-counteracting mechanisms discussed above are intrinsically stochastic and are expected to vary significantly from one dwarf galaxy to another depending on their individual assembly histories and environments. Our analysis does not establish whether GC survival is driven by one mechanism or by several acting together. We therefore consider it possible that the long-term survival of GCs at large galactocentric radii results from the combined action of multiple processes, a hypothesis that requires further investigation.

\section{Summary}

We have investigated the dynamical-friction timing problem of GCs in dwarf galaxies using the \Euclid ERO observations of the Fornax and Perseus galaxy clusters. Extending the classical analysis of the Fornax dwarf galaxy to several hundred systems, we find that the timing problem is not restricted to Fornax dSph, but is present in a substantial fraction of dwarf galaxies in both environments. Relaxing the assumptions on GC line-of-sight positions, orbital eccentricities, and host halo masses can reduce the number of affected systems, but does not fully account for the observed GC populations.

By reconstructing the orbital evolution of the Perseus GCs back to $z=3$ in realistic evolving dwarf galaxy potentials, we further find that their inferred spatial distribution extends to large galactocentric distances, where the gas densities and pressures may be insufficient for massive cluster formation. This difficulty is further reinforced by the more compact formation regions predicted by cosmological simulations and traced by JWST observations. A predominantly ex situ origin appears insufficient to explain the present-day GC populations, suggesting that a substantial in situ population must have survived despite the expected effects of dynamical friction. Processes that reduce or counteract orbital decay, including galaxy mass evolution, tidal stripping, and mergers, may therefore play an important role in shaping GC systems over cosmic time.

Our analysis relies on simplifying assumptions, including projected GC distances, initially circular orbits, constant GC masses, and halo masses inferred from a stellar-to-halo mass relation. Future \Euclid data releases will provide much larger GC samples across a wider range of environments. In particular, GC populations around relatively isolated field dwarfs would provide a valuable reference for their evolution with minimal environmental influence. \Euclid and Roman may identify such systems out to $\sim50$--$100\,\mathrm{Mpc}$ within their survey footprints. Comparisons with nearby Local Group dwarfs, including IC~10 and NGC~6822 \citep{Howell26}, will also help assess environmental effects. Spectroscopic follow-up would confirm GC membership, remove contaminants, and provide line-of-sight velocities for comparisons with dynamical models. Together, these data will help determine how environment and inner DM profiles, including CDM cores and those predicted by alternative DM models, shape GC orbital evolution and the timing problem.

\begin{acknowledgements}
PB, TS, and SM acknowledge funding from the CNES postdoctoral fellowship programme. This work was supported by the Action Thématique Galaxies et Cosmologie of the PN ASTRO of CNRS/INSU with INP and IN2P3, co-funded by CEA and CNES. M.P. is supported by the Academy of Finland grant No. 347089. JR acknowledges financial support from Plan Propio de Investigación 
2025 submodalidad 2.3 of the University of Córdoba.
\AckEC
\AckERO
\end{acknowledgements}

\bibliography{Euclid,mybib}

\begin{appendix}

\section{Methods}\label{Meth}

\begin{figure}[!t]
    \centering
    \includegraphics[width=\linewidth]{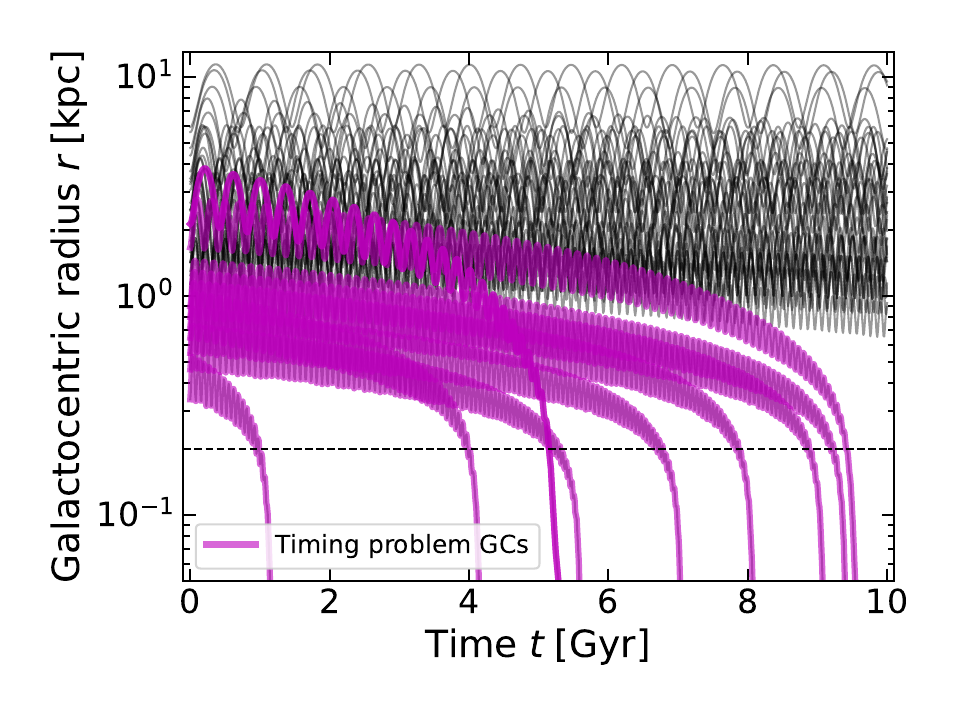}
    \caption{Similar to Fig.~\ref{fig0}, but GCs on eccentric orbits ($e=0.9$).}
    \label{figA1}
\end{figure}

\subsection{GC candidate samples}

The GC candidate samples are drawn from those of two \Euclid\ ERO fields, pointed at the Fornax galaxy cluster (at about 20\,Mpc distance) and the Perseus galaxy cluster (at about 72\,Mpc). These samples, respectively presented by \citet{saifollahi2025_perseus} and \citet{saifollahi2025_fornax}, include GC candidates associated with dwarf galaxies. The structural and photometric properties of the dwarf galaxies, including their stellar masses and effective radii, are taken from \citet{saifollahi2025_fornax} and \citet{fds} for the Fornax cluster, and from \citet{EROPerseusOverview} and \citet{EROPerseusDGs} for the Perseus cluster. The dwarf galaxy sample is dominated by early-type systems, with ultra-diffuse galaxies accounting for approximately $10\%$ of the overall sample. The positions of individual GCs are measured with sub-pixel accuracy, corresponding to uncertainties of only a few parsecs. However, the dominant uncertainty on their projected galactocentric distances arises from the determination of the galaxy centre, particularly for non-nucleated dwarf galaxies. We estimate this uncertainty to be of the order of one to two pixels, corresponding to approximately $10$--$20\,\mathrm{pc}$ for Fornax and $35$--$70\,\mathrm{pc}$ for Perseus galaxy clusters.

Before investigating the dynamical evolution of \Euclid\ GCs within their host dwarf galaxies, we apply a set of selection criteria to retain the most robust GC candidates. The initial ERO sample consists of 47 and 6653 GC candidates, distributed across 16 and 826 dwarf galaxies in the Fornax and Perseus clusters, respectively (see Table~\ref{tab1}). The GC candidates span the magnitude range $-11.2 < M_{I_{\rm E}} < -7$. We retain only GCs with $M_{I_{\rm E}} < -8$, where the GC catalogues are expected to be $\gtrsim90\%$ and $\gtrsim80\%$ complete in Fornax and Perseus, respectively \citep{saifollahi2025_fornax,saifollahi2025_perseus}. In addition, we exclude objects with projected galactocentric radii smaller than $0.2\,\mathrm{kpc}$, as these are more likely to be NSCs. This criterion removes 4 and 226 objects from the Fornax and Perseus galaxy cluster samples, respectively. Applying these criteria reduces our sample to approximately 4500 GCs across both environments, which still provides a statistically significant data set (see Table~\ref{tab1}). The GC masses are estimated using
\begin{equation}
    M_{\mathrm{GC}} = 1.8 \times 10^{-0.4\,(M_{I_{\rm E}} + 0.5 - 4.82)}\,M_\odot.
    \label{Eq1}
\end{equation}
This equation assumes an average $M/{L_{\textit{V}}} = 1.8$ for old metal-poor single stellar populations \citep{2003MNRAS.344.1000B}, an average offset of $-0.5$ between {\it V}-band and \IE-band for such a stellar population (\citealp{saifollahi2025_fornax} in the appendix), and the {\it V}-band absolute magnitude of the Sun \citep{2018ApJS..236...47W}. This results in GC masses in the range $1.5 \times 10^{5}$ to $3.1 \times 10^{6}\,M_\odot$ for the selected sample.

\begin{figure}[!t]
    \centering
    \includegraphics[width=\linewidth]{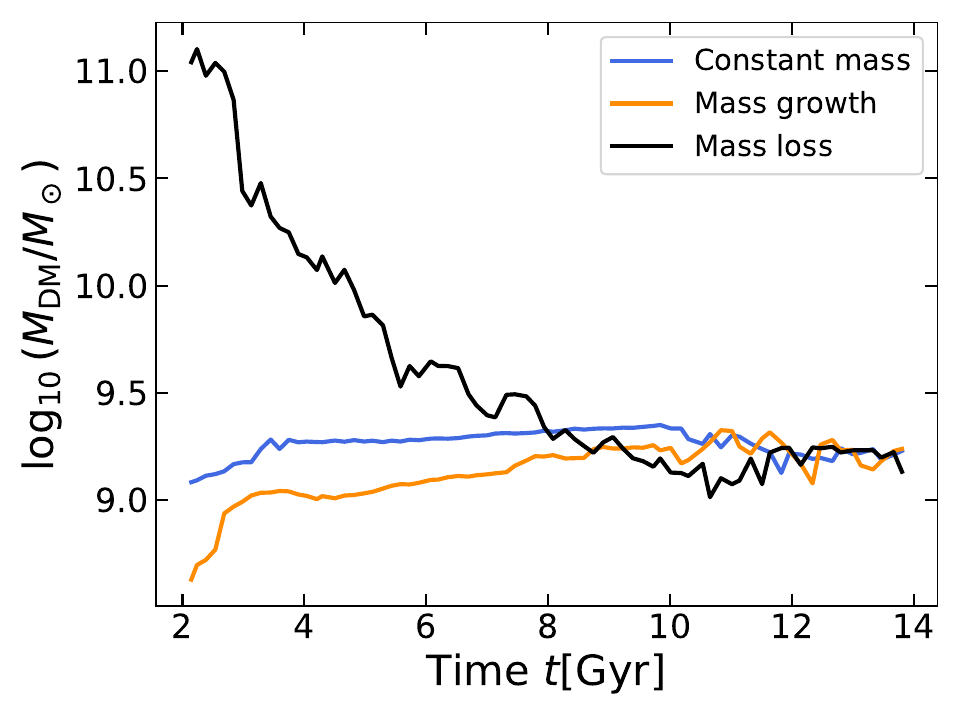}
    \caption{Evolution of the DM halo mass as a function of cosmic time between $z=3$ and $z=0$ for three dwarf galaxies extracted from the TNG50 simulation. We show three representative evolutionary scenarios: a static halo with constant mass (blue), a dwarf halo experiencing gradual mass growth (orange), and a dwarf halo undergoing mass loss (black).}
    \label{figA2}
\end{figure}

\begin{figure*}[!t]
    \centering
    \includegraphics[width=\linewidth]{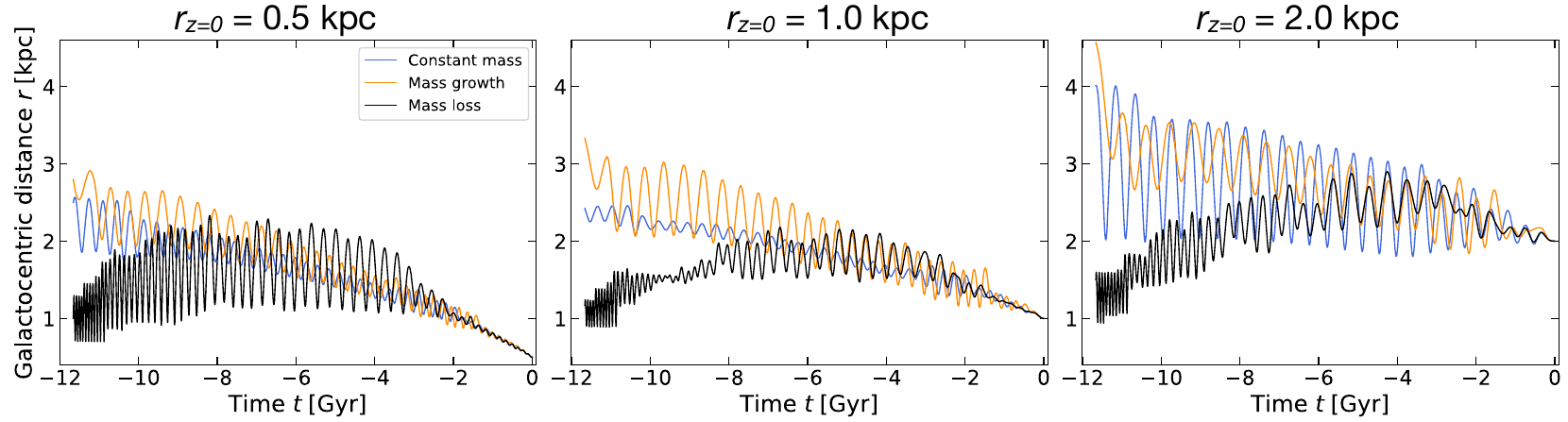}
    \caption{Evolution of GC galactocentric distances integrated backward in time under different host halo mass evolution scenarios. The three panels show the orbital evolution of GCs initialised at present-day galactocentric distances of $r_{z=0}=0.5$, $1.0$, and $2.0\,\mathrm{kpc}$, respectively. The blue, orange, and black curves correspond to constant halo mass, halo mass growth, and halo mass loss scenarios.}
    \label{fig5}
\end{figure*}

\subsection{Dwarf galaxy sample}

Each GC is associated with a host dwarf galaxy, which we model as a spherical gravitational potential with a NFW profile \citep{NFW}, as predicted by CDM, and characterise by its halo mass $M_{\mathrm{DM}}$ and scale radius $r_{\mathrm{s}}$. We estimate the total DM halo mass from the observed stellar mass $M_{\star}$ by adopting the stellar-to-halo mass relation derived from abundance matching \citep{2010ApJ...717..379B}. We note, however, that this relation is poorly constrained and exhibits substantial scatter at the low halo masses relevant here, and that its use therefore involves a significant extrapolation for the least massive dwarfs in our sample. Alternative stellar-to-halo mass relations may affect the inferred halo masses. At the low-mass end, \citet{Danieli23} infer higher halo masses at fixed $M_{\star}$ than \citet{2010ApJ...717..379B}. As these haloes would have lower central densities, dynamical friction would be weaker, potentially reducing the timing problem. We therefore retain \citet{2010ApJ...717..379B} as our fiducial relation for constructing present-day potentials. This choice is consistent with the rotation-curve masses of isolated dwarfs studied by \citet{Read19} for $7 < \log_{10}(M_{\star}/M_\odot) < 8$. In addition, dwarf galaxies in galaxy clusters may have experienced tidal stripping of their DM halos, such that their present-day halo masses could be lower than those inferred from a field-galaxy stellar-to-halo mass relation. The dwarf galaxies considered in our sample span stellar masses in the range $4.9 < \log_{10}(M_{\star}/M_\odot) < 9.6$ and DM halo masses in the range $9.3 < \log_{10}(M_{\rm h}/M_\odot) < 11.36$. Given the inferred halo mass, the scale radius $r_{\mathrm{s}}$ is determined using results from cosmological $N$-body simulations \citep{2014MNRAS.441.3359D}, implemented via the \texttt{COLOSSUS} package \citep{COLOSSUS}. For halos below the calibrated mass range of this relation ($<10^{10}\,M_\odot$), we extrapolate the \citet{2014MNRAS.441.3359D} relation to the lowest halo masses in our sample ($\sim 10^{9.3}\,M_\odot$). Across the halo-mass range relevant to our \Euclid dwarfs, the \citet{Ludlow16} relation predicts concentrations lower than those from \citet{2014MNRAS.441.3359D} by factors that decrease from 1.5 to 1.2 as halo mass increases. These lower concentrations imply weaker dynamical friction and consequently longer GC inspiral times. Moreover, the \citet{2014MNRAS.441.3359D} relation lies within the uncertainty band of the concentration--mass relation measured by \citet{Wang20} at \Euclid dwarf halo masses. In models including baryons, the stellar component is represented by a Hernquist profile, parameterised by the observed stellar mass and effective radius. Because the dwarf potential is dominated by DM, the baryonic contribution remains weak even for the cuspy Hernquist profile (see Fig.~\ref{fig0}). A cored stellar profile would reduce it further and is therefore not expected to significantly affect our results. Our choice thus provides a conservative estimate of baryonic dynamical friction.

\subsection{Implementation of dynamical friction}

To compute the dynamics of our GCs over 10 Gyr, it is essential to include dynamical friction in our modelling. This process plays a key role in the deceleration and orbital energy loss of GCs within dwarf galaxies. The dynamical-friction force scales with the square of the GC mass and with the local density of the host galaxy, implying that dynamical friction is more efficient for massive GCs orbiting in dense environments. The characteristic timescale over which the apocentre of a GC is significantly reduced by dynamical friction can be approximated as $t_{\mathrm{fric}} \sim M_{\mathrm{dw}}(r)/M_{\mathrm{GC}}\,t_{\mathrm{dyn}}$, where $M_{\mathrm{GC}}$ denotes the GC mass, $M_{\mathrm{dw}}(r)$ is the mass of the host dwarf galaxy enclosed within the GC's galactocentric radius $r$, and $t_{\mathrm{dyn}}$ is the dynamical (orbital) timescale \citep{2008gady.book.....B,DynamicsAstrophysicsGalaxies}. In dwarf galaxies, the enclosed mass in the central regions can be comparable to the mass of a GC, making dynamical friction particularly efficient and capable of driving significant orbital decay on timescales comparable to the Hubble time. Our treatment of dynamical friction follows the semi-analytic prescription of \citet{Petts15}, which extends the \citet{Chandra43} formalism by adopting radially varying minimum and maximum impact parameters. These enter the Coulomb logarithm, $\ln\Lambda=\ln(b_{\max}/b_{\min})$, which accounts for the range of impact parameters contributing to the cumulative gravitational scattering responsible for dynamical friction. For an extended object such as a GC, the minimum impact parameter is set by the larger of the impact parameter for a $90^\circ$ deflection, $G_\sfont{N} M_{\rm obj}/v^2$, and the object's half-mass radius, $r_{\rm hm}$, that is, $b_{\min}=\max(r_{\rm hm},G_\sfont{N} M_{\rm obj}/v^2)$. The maximum impact parameter, $b_{\max}$, corresponds to the spatial scale over which the density of the host galaxy can be considered approximately constant, following \citet{Petts15}. Here, $G$ is the gravitational constant. This prescription has been shown to provide excellent agreement with $N$-body simulations for NFW and Hernquist distributions without requiring parameter fine-tuning. Although the original \citet{Chandra43} formalism assumes an infinite and homogeneous background, the \citet{Petts15} prescription accounts for the finite size of GCs explicitly through $r_{\rm hm}$ in $b_{\min}$ and for the spatially varying background through the radial dependence of the impact parameters. More generally, the validity of this approach can be understood from the fact that dynamical friction in realistic systems arises from resonant interactions, which, when treated as a continuum, recover Chandrasekhar’s expression \citep{Tremaine84,Weinberg86}. We therefore apply this prescription locally along the orbit, noting that its validity is expected to hold in approximately spherical systems. Extensions to strongly non-spherical environments, such as discs or triaxial galaxies, remain uncertain. Dynamical friction is computed using the total density and a single velocity dispersion derived from the combined potential, assuming a constant present-day GC mass, as given by Eq.~\eqref{Eq1}, and a fixed half-mass radius of $10\,\mathrm{pc}$. In practice, the dynamical friction acceleration is added to the Newtonian gravitational acceleration and acts opposite to the GC velocity relative to its host. We neglect further mass loss over the $10\,\mathrm{Gyr}$ forward integration, which is expected to remain limited given the relatively weak tidal fields of dwarf galaxies \citep{Georgiev09,Penarrubia2009,Kruijssen15}, but would otherwise reduce the efficiency of dynamical friction. This choice corresponds to a conservative upper limit for GC sizes, consistent with the largest systems observed in the MW. Adopting smaller, more typical sizes (e.g., $1$--$3\,\mathrm{pc}$) would increase the efficiency of dynamical friction and further reduce the infall times. Moreover, direct measurements of the sizes of the GC candidates are not available from the current \Euclid ERO data and will require additional high-resolution observations.

Our initial modelling also relies on the following assumptions for GC orbits. We assume that the GCs are initialised at positions corresponding to their present-day projected distances, and that they are on circular orbits ($e=0$) at these radii. GC orbits are evolved for $10\,\mathrm{Gyr}$ within a static NFW potential. We adopt a fiducial timescale of $10\,\mathrm{Gyr}$, motivated by both observational constraints and theoretical expectations for the ages of GCs. The classical timing problem was originally identified in the Fornax dSph, whose GCs are predominantly older than $10\,\mathrm{Gyr}$ \citep{Boer16}. More generally, observations indicate that most GCs in the Milky Way and M31 are similarly old, with the majority of M31 GCs consistent with ages exceeding $10\,\mathrm{Gyr}$ \citep{Vandenberg13,usher24}. This is also supported by age measurements in the dwarf galaxy Eridanus II, whose GC has an estimated age of $13.2\,\mathrm{Gyr}$ \citep{Weisz23}. These observations are consistent with cosmological GC formation models, which generally predict that most surviving GCs formed more than $10\,\mathrm{Gyr}$ ago \citep{Valenzuela25}. Furthermore, JWST observations have revealed candidate proto-GCs at high redshift providing direct evidence that massive compact star clusters were already forming during the epoch of reionization \citep{Vanzella23,adamo24}. Taken together, these findings support the adoption of $10\,\mathrm{Gyr}$ as a physically motivated reference timescale for investigating the GC timing problem. The individual ages of the \Euclid GCs are not known, however, and a younger subpopulation cannot be ruled out. A few of our initial assumptions will be relaxed in Sect.\,\ref{subsc:robustness}. We stored the orbital positions at $10\,\mathrm{Myr}$ intervals. The integrations are performed using the fast C-based integrator \texttt{dop853\_c}, implemented in the publicly available code \texttt{galpy} \citep{Bovy15}, which takes smaller adaptive internal steps. In terms of computational performance, evolving $\sim 4500$ GCs over $10\,\mathrm{Gyr}$ requires approximately $0.04$ CPU hours.

\section{Impact of orbital eccentricity}

Figure~\ref{figA1} illustrates the orbital evolution of the Fornax cluster GCs when adopting highly eccentric orbits ($e=0.9$), as discussed in Sect.~2.3.2. We initialise each GC at pericentre, set to its present-day projected distance, so that it can reach a larger apocentre and spend part of its orbit in the lower-density outer regions, where dynamical friction is weaker.

\section{Different evolution of dwarf DM mass from TNG50 simulation}

Figure~\ref{figA2} illustrates representative dwarf galaxy halo mass histories extracted from TNG50, highlighting the different evolutionary scenarios discussed in Sect.~4.1.

\end{appendix}

\label{LastPage}
\end{document}